\documentclass[twocolumn,twocolappendix]{aastex631}

\usepackage[dvipsnames]{xcolor}
\definecolor{linkcolor}{rgb}{0.1, 0.5, 0.7}

\usepackage{acronym}
\usepackage{lmodern}
\usepackage{amssymb}
\usepackage{amsmath}
\usepackage{physics}
\usepackage{orcidlink}
\usepackage{xspace}
\usepackage{makecell}
\usepackage[normalem]{ulem}

\usepackage{eso-pic}

\newacro{PE}[PE]{parameter estimation}
\newacro{GW}[GW]{gravitational-wave}
\newacro{GWTC-3}[GWTC-3.0]{third gravitational-wave transient catalog}
\newacro{GWTC-2}[GWTC-2.0]{second gravitational-wave transient catalog}
\newacro{GWTC-4}[GWTC-4.0]{Fourth Gravitational-Wave Transient Catalog}
\newacro{GWTC-5}[GWTC-5.0]{Fifth Gravitational-Wave Transient Catalog}
\newacro{GWTC}[GWTC]{gravitational wave transient catalog}
\newacro{LVK}[LVK]{LIGO-Virgo-Kagra collaboration}
\newacro{O4}[O4]{fourth observing run}
\newacro{O3}[O3]{third observing run}
\newacro{HMC}[HMC]{Hamiltonian Monte Carlo}
\newacro{MC}[MC]{Monte Carlo}
\newacro{NUTS}[NUTS]{No-U-Turn Sampler}
\newacro{IID}[IID]{identically and independently distributed}
\newacro{CDF}[CDF]{Cumulative Distribution Function}
\newacro{SFR}[SFR]{star formation rate}
\newacro{KDE}[KDE]{kernel density estimate}
\newacro{BBH}[BBH]{binary black-hole}
\newacro{BNS}[BNS]{binary neutron star}
\newacro{NSBH}[NSBH]{neutron star-black hole binary}
\newacro{NS}[NS]{neutron star}
\newacro{BH}[BH]{black hole}
\newacro{PISN}[PISN]{pair-instability supernova}

\newacro{PPC}[PPC]{posterior predictive check}
\newacro{MI}[MI]{mutual information}
\newacro{CAR}[CAR]{conditional autoregressive}
\newacro{ICAR}[ICAR]{intrinsic conditional autoregressive}
\newacro{PDF}[PDF]{probability density function}
\newacro{KL}[KL]{Kullback--Leibler}
\newacro{JS}[JS]{Jensen--Shannon}

\newacro{XLA}[XLA]{Accelerated Linear Algebra}
\newacro{HLV}[HLV]{Hanford, Livingston and Virgo}
\newacro{SNR}[SNR]{signal-to-noise ratio}
\newacro{IID}[IID]{independent and identically distributed}
\newacro{PSD}[PSD]{power spectral density}
\newacro{DAG}[DAG]{directed acyclic graph}

\newacro{CE}[CE]{common-envelope}
\newacro{OC}[OC]{open cluster}
\newacro{NSC}[NSC]{nuclear star cluster}
\newacro{CHE}[CHE]{chemically-homogeneous evolution}
\newacro{GC}[GC]{globular cluster}
\newacro{AGN}[AGN]{active galactic nuclei}
\newacro{SMT}[SMT]{stable mass transfer}
\newacro{1G}[1G]{first-generation}
\newacro{2G}[2G]{second-generation}
\usepackage{dashrule}
\usepackage[absolute,overlay]{textpos}

\makeatletter
\newcommand{\pndef}[2]{\expandafter\def\csname pn@#1\endcsname{#2}}
\newcommand{\pn}[1]{\ifcsname pn@#1\endcsname\csname pn@#1\endcsname\else\textbf{??}\@latex@warning{Paper number `#1' undefined}\fi}
\makeatother
\pndef{xi.one.pp.c}{0.35^{+0.21}_{-0.12}}
\pndef{xi.one.gi.c}{0.29^{+0.19}_{-0.13}}
\pndef{xi.two.pp.c}{0.19^{+0.17}_{-0.09}}
\pndef{xi.two.gi.c}{0.17^{+0.16}_{-0.08}}
\pndef{xi.two.pp.30}{0.11^{+0.06}_{-0.04}}
\pndef{xi.two.gi.30}{0.12^{+0.08}_{-0.05}}

\pndef{rc.dip13.range}{[12.1,15.0]}
\pndef{rc.one.pp.dip13.R}{-0.69^{+0.94}_{-1.11}}
\pndef{rc.one.pp.dip13.PR}{88\%}
\pndef{rc.one.gi.dip13.R}{-0.69^{+1.10}_{-1.26}}
\pndef{rc.one.gi.dip13.PR}{84\%}
\pndef{rc.two.pp.dip13.R}{-0.77^{+1.05}_{-1.33}}
\pndef{rc.two.pp.dip13.PR}{88\%}
\pndef{rc.two.gi.dip13.R}{-1.12^{+1.36}_{-1.64}}
\pndef{rc.two.gi.dip13.PR}{90\%}
\pndef{rc.peak20.range}{[17.2,21.3]}
\pndef{rc.one.pp.peak20.R}{0.24^{+0.57}_{-0.62}}
\pndef{rc.one.pp.peak20.PR}{74\%}
\pndef{rc.one.gi.peak20.R}{0.34^{+0.64}_{-0.67}}
\pndef{rc.one.gi.peak20.PR}{80\%}
\pndef{rc.two.pp.peak20.R}{0.43^{+0.64}_{-0.70}}
\pndef{rc.two.pp.peak20.PR}{85\%}
\pndef{rc.two.gi.peak20.R}{0.70^{+0.72}_{-0.71}}
\pndef{rc.two.gi.peak20.PR}{95\%}
\pndef{rc.dip45.range}{[40.2,51.3]}
\pndef{rc.one.pp.dip45.R}{-0.34^{+0.64}_{-0.65}}
\pndef{rc.one.pp.dip45.PR}{81\%}
\pndef{rc.one.gi.dip45.R}{-0.09^{+0.76}_{-0.78}}
\pndef{rc.one.gi.dip45.PR}{57\%}
\pndef{rc.two.pp.dip45.R}{-0.35^{+0.63}_{-0.68}}
\pndef{rc.two.pp.dip45.PR}{83\%}
\pndef{rc.two.gi.dip45.R}{-0.31^{+0.72}_{-0.76}}
\pndef{rc.two.gi.dip45.PR}{76\%}
\pndef{rc.peak60.range}{[56.0,67.8]}
\pndef{rc.one.pp.peak60.R}{0.05^{+0.85}_{-0.88}}
\pndef{rc.one.pp.peak60.PR}{54\%}
\pndef{rc.one.gi.peak60.R}{0.13^{+0.91}_{-0.95}}
\pndef{rc.one.gi.peak60.PR}{59\%}
\pndef{rc.two.pp.peak60.R}{0.56^{+0.89}_{-1.01}}
\pndef{rc.two.pp.peak60.PR}{82\%}
\pndef{rc.two.gi.peak60.R}{0.65^{+0.95}_{-1.01}}
\pndef{rc.two.gi.peak60.PR}{87\%}
\pndef{rc.one.pp.c20.C}{0.93^{+1.34}_{-1.14}}
\pndef{rc.one.pp.c20.PC}{91\%}
\pndef{rc.one.gi.c20.C}{1.05^{+1.36}_{-1.30}}
\pndef{rc.one.gi.c20.PC}{90\%}
\pndef{rc.two.pp.c20.C}{1.18^{+1.58}_{-1.25}}
\pndef{rc.two.pp.c20.PC}{94\%}
\pndef{rc.two.gi.c20.C}{1.82^{+1.75}_{-1.55}}
\pndef{rc.two.gi.c20.PC}{97\%}
\pndef{rc.one.pp.c60.C}{0.37^{+0.95}_{-0.91}}
\pndef{rc.one.pp.c60.PC}{76\%}
\pndef{rc.one.gi.c60.C}{0.21^{+0.89}_{-0.85}}
\pndef{rc.one.gi.c60.PC}{65\%}
\pndef{rc.two.pp.c60.C}{0.90^{+1.14}_{-1.17}}
\pndef{rc.two.pp.c60.PC}{90\%}
\pndef{rc.two.gi.c60.C}{0.97^{+1.05}_{-1.16}}
\pndef{rc.two.gi.c60.PC}{92\%}
\pndef{rc.low.range}{[12.1,21.3]}
\pndef{rc.high.range}{[40.2,67.8]}
\pndef{r35.one.pp.P}{57\%}
\pndef{r35.one.gi.P}{72\%}
\pndef{r35.two.pp.P}{22\%}
\pndef{r35.two.gi.P}{45\%}

\pndef{k8.one.dip13.range}{[9.9,17.9]}
\pndef{k8.one.pp.dip13.P}{93\%}
\pndef{k8.one.pp.dip13.loc}{13.7^{+2.6}_{-1.3}}
\pndef{k8.one.gi.dip13.P}{93\%}
\pndef{k8.one.gi.dip13.loc}{13.2^{+2.1}_{-0.9}}
\pndef{k8.one.peak20.range}{[13.4,25.4]}
\pndef{k8.one.pp.peak20.P}{93\%}
\pndef{k8.one.pp.peak20.loc}{18.1^{+3.1}_{-3.2}}
\pndef{k8.one.gi.peak20.P}{93\%}
\pndef{k8.one.gi.peak20.loc}{17.5^{+2.6}_{-2.5}}
\pndef{k8.one.dip25.range}{[17.9,33.0]}
\pndef{k8.one.pp.dip25.P}{96\%}
\pndef{k8.one.pp.dip25.loc}{25.6^{+4.6}_{-4.5}}
\pndef{k8.one.gi.dip25.P}{98\%}
\pndef{k8.one.gi.dip25.loc}{25.1^{+3.6}_{-3.1}}
\pndef{k8.one.peak30.range}{[25.4,50.0]}
\pndef{k8.one.pp.peak30.P}{92\%}
\pndef{k8.one.pp.peak30.loc}{32.7^{+2.5}_{-5.1}}
\pndef{k8.one.gi.peak30.P}{97\%}
\pndef{k8.one.gi.peak30.loc}{32.5^{+2.5}_{-3.5}}
\pndef{k8.one.peak60.range}{[50.0,90.0]}
\pndef{k8.one.pp.peak60.P}{37\%}
\pndef{k8.one.pp.peak60.loc}{55.2^{+6.3}_{-3.0}}
\pndef{k8.one.gi.peak60.P}{9\%}
\pndef{k8.one.gi.peak60.loc}{55.0^{+6.7}_{-2.7}}
\pndef{k8.two.dip13.range}{[9.8,19.3]}
\pndef{k8.two.pp.dip13.P}{96\%}
\pndef{k8.two.pp.dip13.loc}{13.8^{+2.8}_{-1.2}}
\pndef{k8.two.gi.dip13.P}{98\%}
\pndef{k8.two.gi.dip13.loc}{13.6^{+1.7}_{-0.9}}
\pndef{k8.two.peak20.range}{[13.6,26.1]}
\pndef{k8.two.pp.peak20.P}{96\%}
\pndef{k8.two.pp.peak20.loc}{18.9^{+3.2}_{-3.4}}
\pndef{k8.two.gi.peak20.P}{97\%}
\pndef{k8.two.gi.peak20.loc}{19.4^{+2.5}_{-2.8}}
\pndef{k8.two.dip25.range}{[19.3,28.8]}
\pndef{k8.two.pp.dip25.P}{63\%}
\pndef{k8.two.pp.dip25.loc}{24.2^{+3.1}_{-3.3}}
\pndef{k8.two.gi.dip25.P}{68\%}
\pndef{k8.two.gi.dip25.loc}{25.0^{+2.2}_{-2.9}}
\pndef{k8.two.peak30.range}{[26.1,50.0]}
\pndef{k8.two.pp.peak30.P}{54\%}
\pndef{k8.two.pp.peak30.loc}{29.2^{+3.7}_{-2.0}}
\pndef{k8.two.gi.peak30.P}{66\%}
\pndef{k8.two.gi.peak30.loc}{30.2^{+2.2}_{-2.4}}
\pndef{k8.two.peak60.range}{[50.0,90.0]}
\pndef{k8.two.pp.peak60.P}{61\%}
\pndef{k8.two.pp.peak60.loc}{58.1^{+6.8}_{-5.1}}
\pndef{k8.two.gi.peak60.P}{51\%}
\pndef{k8.two.gi.peak60.loc}{58.1^{+6.8}_{-4.9}}

\pndef{k4.one.pp.dip13.P}{96\%}
\pndef{k4.one.pp.dip13.loc}{13.8^{+2.9}_{-1.4}}
\pndef{k4.one.gi.dip13.P}{93\%}
\pndef{k4.one.gi.dip13.loc}{13.2^{+2.2}_{-0.8}}
\pndef{k4.one.pp.peak20.P}{96\%}
\pndef{k4.one.pp.peak20.loc}{18.0^{+3.4}_{-3.5}}
\pndef{k4.one.gi.peak20.P}{93\%}
\pndef{k4.one.gi.peak20.loc}{17.5^{+2.8}_{-2.5}}
\pndef{k4.one.pp.dip25.P}{97\%}
\pndef{k4.one.pp.dip25.loc}{25.7^{+4.8}_{-4.7}}
\pndef{k4.one.gi.dip25.P}{98\%}
\pndef{k4.one.gi.dip25.loc}{25.1^{+3.7}_{-3.2}}
\pndef{k4.one.pp.peak30.P}{95\%}
\pndef{k4.one.pp.peak30.loc}{32.5^{+2.9}_{-5.7}}
\pndef{k4.one.gi.peak30.P}{97\%}
\pndef{k4.one.gi.peak30.loc}{32.7^{+2.5}_{-3.8}}
\pndef{k4.one.pp.peak60.P}{55\%}
\pndef{k4.one.pp.peak60.loc}{54.0^{+7.1}_{-2.7}}
\pndef{k4.one.gi.peak60.P}{12\%}
\pndef{k4.one.gi.peak60.loc}{54.5^{+6.6}_{-3.2}}
\pndef{k4.two.pp.dip13.P}{97\%}
\pndef{k4.two.pp.dip13.loc}{13.7^{+3.1}_{-1.3}}
\pndef{k4.two.gi.dip13.P}{98\%}
\pndef{k4.two.gi.dip13.loc}{13.6^{+1.7}_{-1.0}}
\pndef{k4.two.pp.peak20.P}{97\%}
\pndef{k4.two.pp.peak20.loc}{18.8^{+3.5}_{-3.4}}
\pndef{k4.two.gi.peak20.P}{97\%}
\pndef{k4.two.gi.peak20.loc}{19.4^{+2.5}_{-2.8}}
\pndef{k4.two.pp.dip25.P}{74\%}
\pndef{k4.two.pp.dip25.loc}{24.2^{+3.7}_{-3.6}}
\pndef{k4.two.gi.dip25.P}{72\%}
\pndef{k4.two.gi.dip25.loc}{25.0^{+2.4}_{-3.0}}
\pndef{k4.two.pp.peak30.P}{67\%}
\pndef{k4.two.pp.peak30.loc}{28.6^{+4.4}_{-2.3}}
\pndef{k4.two.gi.peak30.P}{69\%}
\pndef{k4.two.gi.peak30.loc}{30.2^{+2.2}_{-3.2}}
\pndef{k4.two.pp.peak60.P}{71\%}
\pndef{k4.two.pp.peak60.loc}{57.8^{+7.1}_{-5.8}}
\pndef{k4.two.gi.peak60.P}{55\%}
\pndef{k4.two.gi.peak60.loc}{57.8^{+7.1}_{-5.3}}

\pndef{k16.one.pp.dip13.P}{88\%}
\pndef{k16.one.pp.dip13.loc}{13.8^{+2.1}_{-1.1}}
\pndef{k16.one.gi.dip13.P}{90\%}
\pndef{k16.one.gi.dip13.loc}{13.4^{+1.7}_{-0.8}}
\pndef{k16.one.pp.peak20.P}{89\%}
\pndef{k16.one.pp.peak20.loc}{18.2^{+2.8}_{-2.8}}
\pndef{k16.one.gi.peak20.P}{91\%}
\pndef{k16.one.gi.peak20.loc}{17.5^{+2.6}_{-2.1}}
\pndef{k16.one.pp.dip25.P}{92\%}
\pndef{k16.one.pp.dip25.loc}{25.6^{+3.8}_{-4.1}}
\pndef{k16.one.gi.dip25.P}{97\%}
\pndef{k16.one.gi.dip25.loc}{25.1^{+3.3}_{-3.0}}
\pndef{k16.one.pp.peak30.P}{87\%}
\pndef{k16.one.pp.peak30.loc}{32.7^{+2.3}_{-3.7}}
\pndef{k16.one.gi.peak30.P}{95\%}
\pndef{k16.one.gi.peak30.loc}{32.5^{+2.2}_{-3.1}}
\pndef{k16.one.pp.peak60.P}{16\%}
\pndef{k16.one.pp.peak60.loc}{56.5^{+4.3}_{-2.3}}
\pndef{k16.one.gi.peak60.P}{3\%}
\pndef{k16.one.gi.peak60.loc}{56.5^{+5.7}_{-2.3}}
\pndef{k16.two.pp.dip13.P}{93\%}
\pndef{k16.two.pp.dip13.loc}{13.9^{+2.4}_{-1.0}}
\pndef{k16.two.gi.dip13.P}{97\%}
\pndef{k16.two.gi.dip13.loc}{13.7^{+1.5}_{-0.9}}
\pndef{k16.two.pp.peak20.P}{93\%}
\pndef{k16.two.pp.peak20.loc}{19.0^{+3.1}_{-2.9}}
\pndef{k16.two.gi.peak20.P}{96\%}
\pndef{k16.two.gi.peak20.loc}{19.4^{+2.4}_{-2.6}}
\pndef{k16.two.pp.dip25.P}{45\%}
\pndef{k16.two.pp.dip25.loc}{23.9^{+2.2}_{-2.5}}
\pndef{k16.two.gi.dip25.P}{50\%}
\pndef{k16.two.gi.dip25.loc}{24.8^{+1.4}_{-2.6}}
\pndef{k16.two.pp.peak30.P}{32\%}
\pndef{k16.two.pp.peak30.loc}{30.3^{+2.6}_{-1.5}}
\pndef{k16.two.gi.peak30.P}{54\%}
\pndef{k16.two.gi.peak30.loc}{30.5^{+1.9}_{-1.5}}
\pndef{k16.two.pp.peak60.P}{44\%}
\pndef{k16.two.pp.peak60.loc}{58.6^{+5.7}_{-3.9}}
\pndef{k16.two.gi.peak60.P}{40\%}
\pndef{k16.two.gi.peak60.loc}{58.6^{+6.1}_{-4.2}}

\pndef{sum.k8.low.minP}{93\%}
\pndef{sum.k8.dip13.locmin}{13.2}
\pndef{sum.k8.dip13.locmax}{13.8}
\pndef{sum.k8.peak20.locmin}{17.5}
\pndef{sum.k8.peak20.locmax}{19.4}
\pndef{sum.dK.max}{2.5}
\pndef{sum.dK.low.max}{0.2}

\newcommand{\comment}[1]{}

\newcommand{\PixelPop}{\textsc{PixelPop}\xspace}
\newcommand{\PPMixture}{\textsc{PixelPop Mixture}\xspace}
\newcommand{\Gwinferno}{\textsc{GWInferno}\xspace}
\newcommand{\GwinfMixture}{\textsc{GWInferno Mixture}\xspace}
\newcommand{\oneparpeak}{\textsc{One parametric peak}\xspace}
\newcommand{\twoparpeaks}{\textsc{Two parametric peaks}\xspace}
\newcommand{\gtwou}{\textsc{Gaussian+Two Uniform}\xspace}
\newcommand{\Default}{\textsc{Default}\xspace}
\newcommand{\Msun}{\ensuremath{\mathrm{M}_\odot}\xspace}
\newcommand{\chieff}{\ensuremath{\chi_\mathrm{eff}}\xspace}

\begin{document}

\title{Support for structure near $20\,M_\odot$ and $60\,M_\odot$ in the GWTC-5.0 binary black hole primary-mass distribution with two independent flexible analyses}

\author[0009-0003-8040-4936]{Sofía Álvarez-López}\email{sofiaal@mit.edu}
\affiliation{LIGO Laboratory, Massachusetts Institute of Technology, Cambridge, MA 02139, USA}
\affiliation{Kavli Institute for Astrophysics and Space Research, Massachusetts Institute of Technology, Cambridge, MA 02139, USA}
\affiliation{Department of Physics, Massachusetts Institute of Technology, Cambridge, MA 02139, USA}

\author[0009-0006-7443-9309]{Ivan Juarez Reyes}
\affiliation{Institute for Fundamental Science, University of Oregon, Eugene, OR 97403, USA}
\affiliation{Department of Physics and Astronomy, University of Oregon, Eugene, OR 97403, USA}

\author[0000-0003-2700-0767]{Salvatore Vitale}
\affiliation{LIGO Laboratory, Massachusetts Institute of Technology, Cambridge, MA 02139, USA}
\affiliation{Kavli Institute for Astrophysics and Space Research, Massachusetts Institute of Technology, Cambridge, MA 02139, USA}
\affiliation{Department of Physics, Massachusetts Institute of Technology, Cambridge, MA 02139, USA}

\author[0000-0002-2916-9200]{Ben Farr}
\affiliation{Institute for Fundamental Science, University of Oregon, Eugene, OR 97403, USA}
\affiliation{Department of Physics and Astronomy, University of Oregon, Eugene, OR 97403, USA}

\author[0000-0002-6121-0285]{Amanda M. Farah}
\affiliation{Canadian Institute for Theoretical Astrophysics, University of Toronto, 60 St George St, Toronto, ON M5S 3H8, Canada}

\date{\today}

\begin{abstract}
Structure in the mass distribution of merging binary black holes (BBHs) can shed light on the astrophysical processes that shape the population.
While previous studies have reported hints of additional structure beyond the prominent features near $10\,\Msun$ and $30\,\Msun$, its significance and morphology remain uncertain and sensitive to modeling assumptions.
In this \emph{Letter}, we analyze the GWTC-5.0 dataset with two independent mixture models that combine parametric peaks with a flexible continuum.
Despite substantially different modeling assumptions, we find striking agreement between the inferred primary-mass distributions.
Across our analyses, we recover a dip near $13\,\Msun$ and a peak near $20\,\Msun$, each with a posterior probability of at least $\pn{sum.k8.low.minP}$, with remarkably consistent locations.
We find that the power-law prescription of the GWTC-5.0 \Default model~\citep{LIGOScientific:2026ctl} is not sufficiently flexible to describe these features.
We also find support for additional structure near $60\,\Msun$ beyond the steep power-law decline of the \Default model, particularly when we model the $\sim30\,\Msun$ feature parametrically, although the morphology of the $\sim60\,\Msun$
feature remains uncertain.
Taken together, our results show that the GWTC-5.0 dataset is sufficiently informative to make robust, data-driven statements about the structure of the BBH mass distribution and to explore its astrophysical origin. 
In particular, the additional mass structure in the continuum, together with its broad effective-spin distribution and support for unequal-mass binaries, is consistent with a contribution from hierarchical mergers to the BBH population.
\end{abstract}

\section{Introduction}
\label{sec:introduction}

As of the \acf{GWTC-5}~\citep{LIGOScientific:2026sit,LIGOScientific:2026ifv,LIGOScientific:2026wfs}, the LIGO~\citep{TheLIGOScientific:2014jea}, Virgo~\citep{TheVirgo:2014hva}, and KAGRA~\citep{KAGRA:2020tym} collaborations (\acs{LVK}) have detected hundreds of merging stellar-mass \acp{BH} via their \ac{GW} signals. Analyzing these observations collectively allows us to characterize the distributions of \ac{BBH} masses, spins, and redshifts
~\citep{LIGOScientific:2026ctl}, and to investigate the astrophysical processes that shape the population.

Structure in the \ac{BBH} mass distribution may contain information about the evolution of \ac{BH} progenitors and the processes by which binaries are assembled~\citep{Mandel:2018hfr, vanSon:2022ylf}.
Stellar and binary evolution might preferentially produce \acp{BH} at certain mass scales~\citep{Stevenson:2019rcw,vanSon:2022myr}, although the predicted mass distributions are subject to significant theoretical uncertainties~\citep{Vink:2011is,Merritt:2025spl,Torniamenti:2025abq,2026arXiv260726147R}. Additional structure may also arise from the superposition of subpopulations with different formation histories~\citep[e.g.,][]{Mapelli:2020vfa,Ivanova:2012vx,Bavera:2020uch,Gerosa:2021mno,Mapelli:2019bnp,Mandel:2021smh,Zevin:2020gbd,Galaudage:2026opk,Berry:2026qni}.
Identifying and characterizing these features can help constrain the astrophysical origins of the \ac{BBH} population.

Several features in the mass distribution have already been identified from~\ac{GW} observations, including a global peak near $10\,\Msun$ and a feature near $30\,\Msun$~\citep[e.g.,][]{LIGOScientific:2020kqk,KAGRA:2021duu,LIGOScientific:2026ctl,Edelman:2021zkw,Edelman:2022ydv,Farah:2023vsc,Godfrey:2023oxb,Rinaldi:2021bhm}.
Previous studies have also reported hints of additional structure near $20\,\Msun$ and $60\,\Msun$~\citep{Tiwari:2020otp,Edelman:2022ydv,Tiwari:2021yvr,Godfrey:2023oxb,MaganaHernandez:2024qkz,Gennari:2025nho,Pierra:2026ffj,Ginat:2026awh,Zeeshan:2026mpr,OShaughnessy:2026xrd,Li:2026iae,DeRenzis:2026hcp}, and a dip near $13\,\Msun$~\citep{Legred:2026oiz}.
However, the significance and morphology of the latter remain uncertain, as they depend on the mass parameterizations~\citep[e.g.,][]{Tiwari:2023xff} and the population models used.
For instance, while the \ac{GWTC-4} analysis reported hints of additional structure near $20\,\Msun$ and $60\,\Msun$~\citep{LIGOScientific:2025pvj}, the more recent \ac{GWTC-5} analysis found no evidence for these features in its primary-mass distribution~\citep{LIGOScientific:2026ctl}.

The identification of these features depends, in part, on the assumptions used to model the mass distribution.
For instance, heuristic parametric models describe the population using simple functional forms, often motivated by astrophysical expectations (e.g., the \textsc{Power Law + Peak}~\citep{Talbot:2018cva} or the more recent \textsc{Broken Power Law + Two Peaks}~\citep{LIGOScientific:2026ctl,LIGOScientific:2025pvj} mass models).
However, parametric models make strong assumptions about the population, and their ability to capture additional structure is constrained by the assumed functional forms.
As a result, the inferred distributions may be biased and subject to model misspecification~\citep{Romero-Shaw:2022ctb,Cheng:2023ddt}, potentially leading to model-driven---not data-driven---conclusions.

Agnostic models, on the other hand, provide greater flexibility by making fewer assumptions about the functional form of the underlying population~\citep[e.g.,][]{Mandel:2016prl,Sadiq:2021fin,Heinzel:2024jlc,Edelman:2021zkw,Edelman:2022ydv,Godfrey:2023oxb,Golomb:2022bon,Tiwari:2020vym,Rinaldi:2021bhm,Rinaldi:2025evs,Callister:2023tgi,Alvarez-Lopez:2025ltt,Ray:2024hos,Ray:2026qer}.
These models can therefore uncover features that may not be captured by more restrictive parametric models, although their greater flexibility comes at the expense of larger statistical uncertainties.
The features recovered by agnostic models can also depend on the choice of priors, particularly those controlling the smoothness of the inferred distribution~\citep{Miller:2026jvo}.

Mixture models provide a way to combine parametric and agnostic approaches by describing the population as a superposition of components with potentially different properties~\citep[e.g.,][]{Tiwari:2020vym,Godfrey:2023oxb,LIGOScientific:2026ctl,LIGOScientific:2025pvj,Rinaldi:2026cjb,Cheng:2026bpc,Alvarez-Lopez:inprep}.
In particular, combining parametric and flexible components allows us to model prominent features explicitly, while allowing the flexible component to identify additional structure without prescribing its location or functional form~\citep{Godfrey:2023oxb,Alvarez-Lopez:2026ymo,Alvarez-Lopez:inprep}.

In this \emph{Letter}, we use two entirely independent mixture models that combine parametric components with either \PixelPop~\citep{Alvarez-Lopez:inprep,Heinzel:2024jlc,Heinzel:2024hva,Alvarez-Lopez:2025ltt} or \Gwinferno~\citep{Edelman:2022ydv,Godfrey:2023oxb} to infer the \ac{BBH} primary-mass distribution, $p(m_1)$, in the \ac{GWTC-5} dataset.
Despite substantially different assumptions about the parametric peaks, the flexible component, and the distributions of other source parameters, we find striking agreement between the two models' results. Our main findings are:

\begin{enumerate}
    \item We find robust support for a dip near $13\,\Msun$ and a peak near $20\,\Msun$ in the primary-mass distribution of \acp{BBH}. 
    The inferred locations are remarkably consistent across our analyses: the median location of the dip lies between $\pn{sum.k8.dip13.locmin}\,\Msun$ and $\pn{sum.k8.dip13.locmax}\,\Msun$, and that of the peak between $\pn{sum.k8.peak20.locmin}\,\Msun$ and $\pn{sum.k8.peak20.locmax}\,\Msun$, with 90\% credible intervals of a few $\Msun$ in each case (see Tab.~\ref{tab:derivatives-with-k}).
    \item Both mixture models recover hints of additional structure near $60\,\Msun$, although its morphology remains uncertain. When we strongly model the $\sim 30\,\Msun$ feature, the posterior draws that exhibit a $\sim60\,\Msun$ peak yield nearly identical measurements for the location across our two mixtures: $\pn{k8.two.pp.peak60.loc}\,\Msun$ and $\pn{k8.two.gi.peak60.loc}\,\Msun$.
    \item We find that the power-law prescription of the \ac{GWTC-5} \Default \ac{BBH} model~\citep{LIGOScientific:2026ctl} is not sufficiently flexible to describe the variation in $p(m_1)$ between $13\,\Msun$ and $20\,\Msun$ (with posterior probabilities $\gtrsim 90\%$ across all analyses) and between $45\,\Msun$ and $60\,\Msun$ (with posterior probabilities $\geq 90\%$ when we strongly model the $\sim30\,\Msun$ feature).
\end{enumerate}

\clearpage
\section{Population Models}\label{sec:models}
We model the \ac{BBH} primary-mass distribution as a mixture of parametric peaks and a flexible component (hereafter, the continuum).
We describe the continuum using either \PixelPop~\citep{Heinzel:2024jlc} or B-splines as implemented in \Gwinferno~\citep{Edelman:2022ydv}.
We refer to these models as \PPMixture~\citep{Alvarez-Lopez:inprep} and \GwinfMixture~\citep{Godfrey:2023oxb}, respectively.

We consider two variants of each mixture model: \oneparpeak and \twoparpeaks.
In \oneparpeak, we parametrically model the global maximum of the $m_1$ distribution, located near $10\,\Msun$~\citep{LIGOScientific:2025pvj}, with a Gaussian distribution.
We use the continuum to infer the remaining structure, including the feature near $30\,\Msun$, without prescribing its functional form.
In \twoparpeaks, we introduce a second Gaussian centered around $35\,\Msun$, allowing the continuum greater flexibility to resolve additional structure in $m_1$.
We note that the peak prescriptions differ between \PPMixture and \GwinfMixture, as detailed in App.~\ref{app:model-details}.

The descriptions of the other source parameters also differ between \PPMixture and \GwinfMixture.
In both \oneparpeak and \twoparpeaks, we consider separate mass-ratio ($q$) and spin distributions for each parametric peak and for the continuum, while all components share a common redshift ($z$) evolution.
In \PPMixture, we model the mass ratio, effective spin ($\chieff$), and redshift parametrically.
In \GwinfMixture, we instead use B-splines for $q$ and the component spins, and a modulated power law for the redshift evolution.
We describe our modeling choices in detail in App.~\ref{app:model-details}. \\

\noindent\textbf{Notation and credible intervals.---}
Throughout this \emph{Letter}, we report numerical results for \PPMixture (\GwinfMixture) and quote 90\% symmetric credible intervals.

\begin{figure*}
\centering
\includegraphics[width=\linewidth]{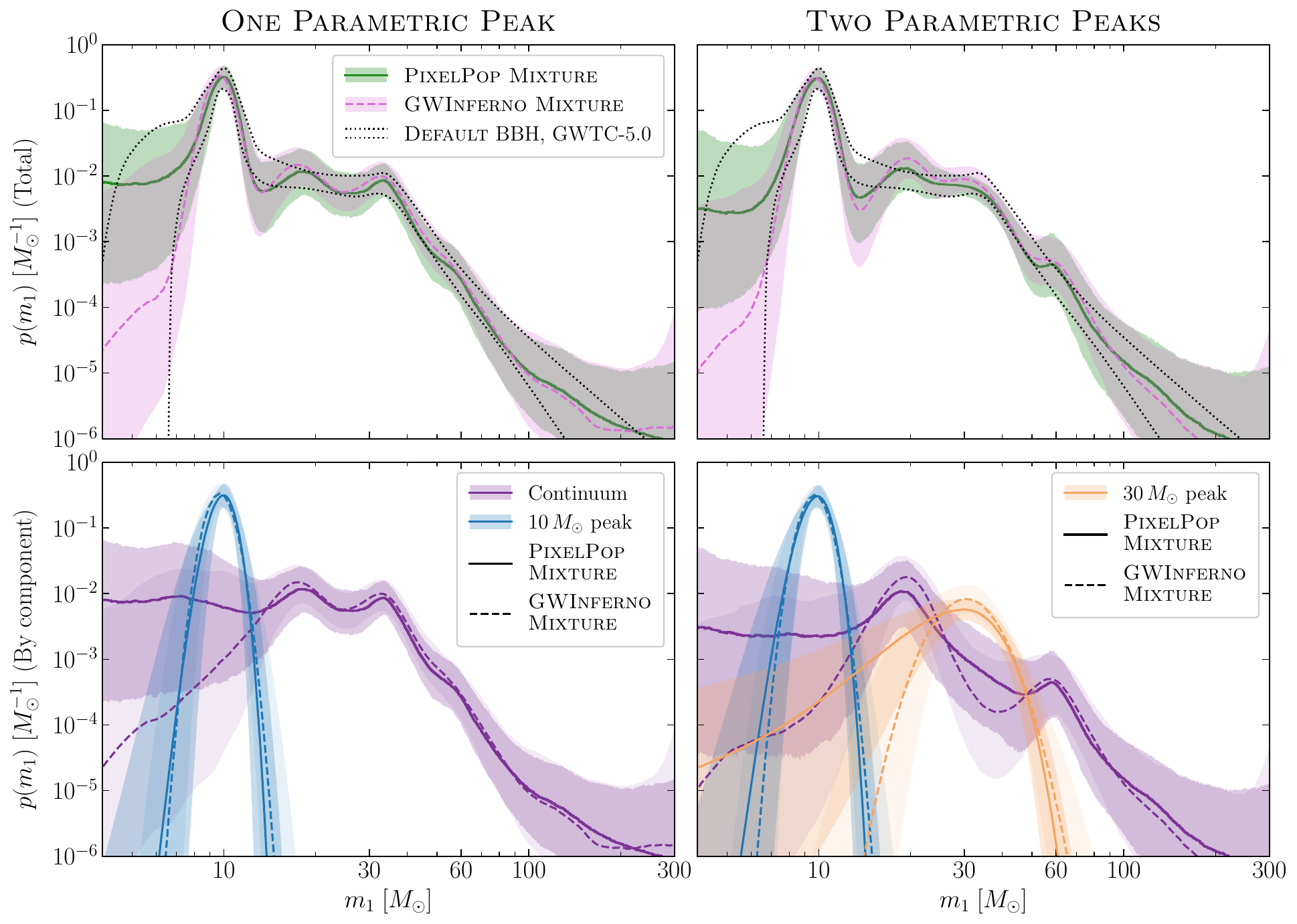}
\caption{The primary-mass distribution of the \ac{BBH} population inferred with \PPMixture and \GwinfMixture for the \oneparpeak (left) and \twoparpeaks (right) variants.
The upper panels show the total distribution, with \PPMixture in green and \GwinfMixture in pink, while the bottom panels show the contributions from the individual components: the continuum (purple) and the parametric peaks near $10\,\Msun$ (blue) and $30\,\Msun$ (orange).
Solid (dashed) lines show the posterior medians for \PPMixture (\GwinfMixture), with shaded regions indicating the 90\% symmetric credible intervals.
For comparison, the dotted black lines in the upper panels show the 90\% credible interval inferred with the \ac{GWTC-5} \Default \ac{BBH} model~\citep{LIGOScientific:2026ctl}.  
}
\label{fig:m1-ppd}
\end{figure*}

\section{Results}\label{sec:results}

Figure~\ref{fig:m1-ppd} shows the primary-mass distribution inferred with the \oneparpeak (left) and \twoparpeaks (right) variants.
The upper panels show the total distribution, $p(m_1)$, inferred with \PPMixture and \GwinfMixture, along with the distribution obtained with the \textsc{Default} BBH model from \ac{GWTC-5}~\citep{LIGOScientific:2026ctl}. The bottom panels show the individual components of both mixture models.

In both variants, we find striking agreement between \PPMixture and \GwinfMixture, despite the significantly different modeling assumptions entering each model.
Both recover the global peak near $10\,\Msun$, as well as additional structure with similar locations and amplitudes at higher masses.
With \oneparpeak, the continuum shows a dip near $13\,\Msun$, and peaks near $20\,\Msun$ and $30\,\Msun$.
We also find a shoulder near $60\,\Msun$ in the continuum of both mixture models, which becomes more prominent when we model the $\sim30\,\Msun$ feature parametrically with \twoparpeaks.

We find that the inferred mixing fractions also agree between our two models.
With \oneparpeak, we infer a continuum mixing fraction of $\xi_c=\pn{xi.one.pp.c}$ ($\pn{xi.one.gi.c}$).
With \twoparpeaks, $\xi_c$ decreases to $\pn{xi.two.pp.c}$ ($\pn{xi.two.gi.c}$), as in this case the feature near $30\,\Msun$ is described by a second parametric component with $\xi_{30\,\Msun}=\pn{xi.two.pp.30}$ ($\pn{xi.two.gi.30}$).

In the remainder of this \emph{Letter}, we focus on the structure near $20\,\Msun$ and $60\,\Msun$.
In App.~\ref{app:30-Msun}, we further characterize the structure at $\sim30\,\Msun$ and find stronger support for a peak in $p(m_1)$ there, when we model it as part of the flexible continuum rather than parametrically as a Gaussian.

\subsection{Support for additional structure relative to the GWTC-5.0 \Default BBH model}\label{sec:comparison-gwtc5}

\begin{figure*}
\centering
\includegraphics[width=\linewidth]{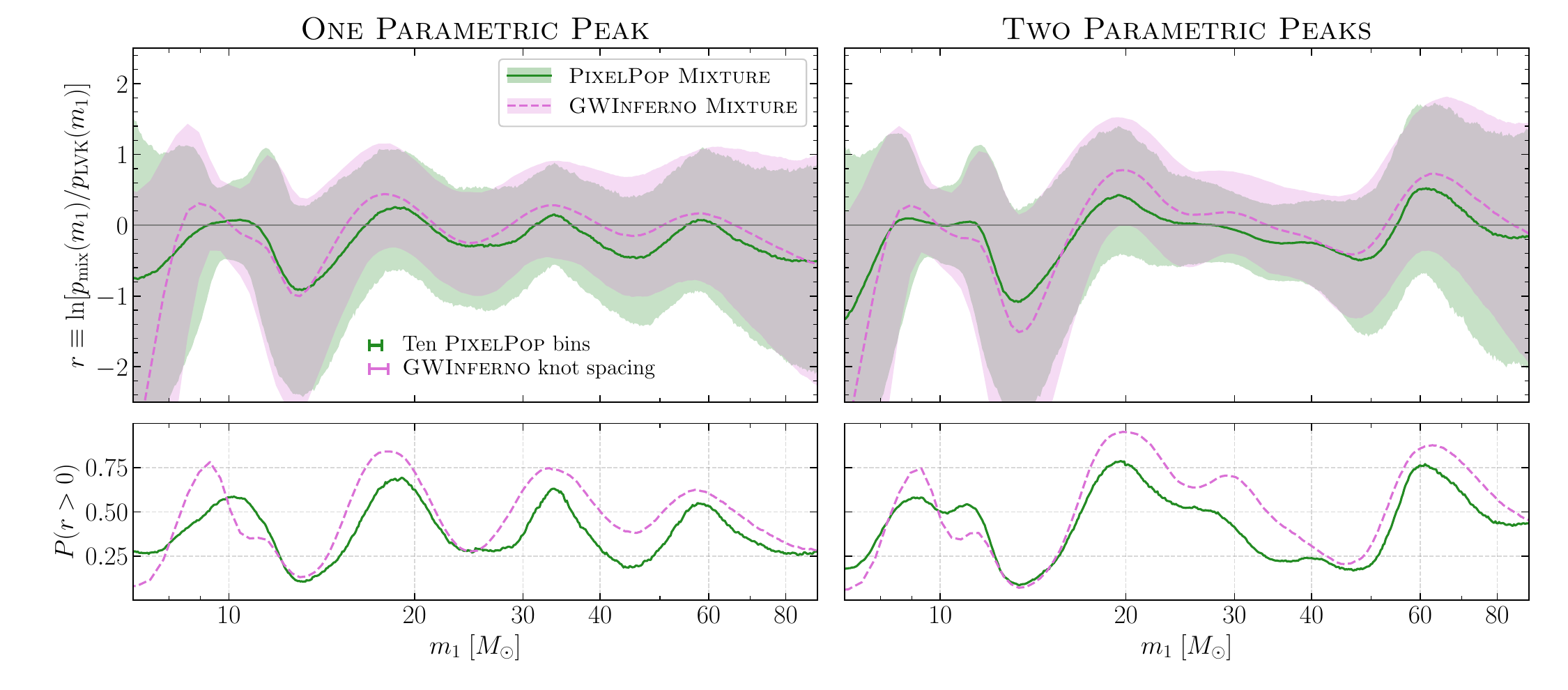}
\caption{
\textit{Top panels:} Pointwise log-ratio $r(m_1)$ between the primary-mass distributions inferred with our mixture models and the \ac{GWTC-5} \Default \ac{BBH} model, using the \oneparpeak (left) and \twoparpeaks (right) variants.
The solid green (dashed pink) lines show the posterior medians for \PPMixture (\GwinfMixture), with the central 90\% credible intervals shaded.
\textit{Bottom panels:} Posterior probability that $r(m_1)>0$, i.e., that the probability density inferred with our mixture models is higher than $p_{\mathrm{LVK}}(m_1)$ at a given primary mass.
We also show the resolution of both mixture models in the upper left panel: the \textsc{GWInferno} knot spacing and the width of ten \textsc{PixelPop} bins.
}
\label{fig:m1-ratio}
\end{figure*}

To quantify the support for the additional structure recovered by our mixture models relative to the \ac{GWTC-5} \Default \ac{BBH} model (hereafter, $p_{\mathrm{LVK}}(m_1)$), we compute the ratio $r(m_1)\equiv\ln[p(m_1)/p_{\mathrm{LVK}}(m_1)]$.
Figure~\ref{fig:m1-ratio} shows the posterior on $r(m_1)$ (top panels), and the probability that $r(m_1)>0$ (bottom panels), calculated by randomly pairing each \PPMixture and \GwinfMixture posterior draw with a \Default \ac{BBH} \ac{GWTC-5} posterior draw~\citep{ligo_scientific_collaboration_2026_20292639}.
We stress that, despite the similarities between the inferred distributions, \PPMixture and \GwinfMixture adopt substantially different resolutions and priors on the smoothness of the continuum. In particular, the characteristic mass scales of the variations in $r(m_1)$ do not correspond to the bin width in \PPMixture or the knot spacing in \GwinfMixture (see Fig.~\ref{fig:m1-ratio}).
It has been shown that spline-based models can occasionally produce spurious structure~\citep{Farah:2023vsc}. 
The fact that we measure features that are not commensurate to the characteristic length scales of the methods, and with two entirely different approaches, gives us confidence that that is not the case for our results. 

Although $r(m_1)$ is consistent with zero across the entire mass range, we find hints of a lower probability density than $p_{\mathrm{LVK}}(m_1)$ near $13\,\Msun$ and $45\,\Msun$, and a higher probability density than $p_{\mathrm{LVK}}(m_1)$ near $20\,\Msun$ and $60\,\Msun$ with both mixture models (see bottom panels of Fig.~\ref{fig:m1-ratio}).
We find stronger support for these residual features with \twoparpeaks, which may reflect a greater flexibility of the continuum to reveal additional structure when the $\sim30\,\Msun$ feature is modeled parametrically.

However, the inferred locations and widths of the residual features may vary across posterior draws, limiting our ability to assess their significance from $r(m_1)$ alone.
We therefore compute two additional statistics that compare the inferred distributions over mass intervals rather than at individual values of $m_1$ (see Tab.~\ref{tab:stats-definitions} for a summary).
Integrating over mass reduces the effect of small fluctuations in $p(m_1)$, particularly between neighboring \PixelPop bins.
We identify four mass intervals, which we label according to the approximate locations of the residual features they surround: $13\,\Msun$, $20\,\Msun$, $45\,\Msun$, and $60\,\Msun$ (see Tab.~\ref{tab:rs-and-cs} for the interval boundaries).
We describe our procedure for selecting these intervals in App.~\ref{app:intervals-R-C}.

\begin{table}[t]
    \centering
    \small
    \setlength{\tabcolsep}{3pt}
    \renewcommand{\arraystretch}{1.15}
    \begin{tabular}{@{}lll@{}}
        \hline\hline
        \textbf{Statistic} & \textbf{Definition} & \textbf{Description} \\
        \hline
        \noalign{\vskip 5pt}
        $r(m_1)$
        & $\displaystyle \ln\!\left[\frac{p(m_1)}{p_{\mathrm{LVK}}(m_1)}\right]$
        & \parbox[c]{0.32\columnwidth}{\raggedright
        Compares probability densities at $m_1$.} \\
        \noalign{\vskip 8pt}
        $R([a,b])$
        & $\displaystyle \ln\!\left[\frac{\int_a^b p(m_1)\,\mathrm{d}m_1}
        {\int_a^b p_{\mathrm{LVK}}(m_1)\,\mathrm{d}m_1}\right]$
        & \parbox[c]{0.32\columnwidth}{\raggedright
        Compares fractions of binaries within $m_1 \in[a,b]$.} \\
        \noalign{\vskip 8pt}
        $C([a,b];[c,d])$
        & $R([a,b])-R([c,d])$
        & \parbox[c]{0.32\columnwidth}{\raggedright
        Compares the relative abundance of binaries between $m_1 \in [a,b]$ and $m_1 \in [c,d]$.} \\
        \noalign{\vskip 5pt}
        \hline\hline
    \end{tabular}
    \caption{Summary of the statistics used to compare the primary-mass distributions inferred with our mixture models, $p(m_1)$, and the \ac{GWTC-5} \Default \ac{BBH} model, $p_{\mathrm{LVK}}(m_1)$.
    Positive (negative) values of $r$ indicate a higher (lower) probability density at $m_1$ than inferred with the \Default model, while positive (negative) values of $R$ indicate a larger (smaller) fraction of binaries in $m_1 \in [a,b]$.
    A positive $C$ indicates a larger relative abundance of binaries in $m_1 \in [a,b]$ compared to $m_1 \in [c,d]$ than inferred with \Default \ac{BBH}.}
    \label{tab:stats-definitions}
\end{table}

\begin{table*}[t]
    \centering
    \small
    \setlength{\tabcolsep}{3pt}
    \renewcommand{\arraystretch}{1.3}
    \begin{tabular}{@{}ll c@{\hspace{4pt}}c@{\hspace{9pt}}
                           c@{\hspace{4pt}}c@{\hspace{15pt}}
                           c@{\hspace{4pt}}c@{\hspace{9pt}}
                           c@{\hspace{4pt}}c@{}}
        \hline\hline
        & & \multicolumn{4}{c}{\textbf{\oneparpeak}}
          & \multicolumn{4}{c}{\textbf{\twoparpeaks}} \\[2pt]
        & & \multicolumn{2}{c}{\shortstack{\textsc{PixelPop}\\\textsc{Mixture}}}
          & \multicolumn{2}{c}{\shortstack{\textsc{GWInferno}\\\textsc{Mixture}}}
          & \multicolumn{2}{c}{\shortstack{\textsc{PixelPop}\\\textsc{Mixture}}}
          & \multicolumn{2}{c}{\shortstack{\textsc{GWInferno}\\\textsc{Mixture}}} \\[3pt]
        Condition & Mass interval [$\Msun$]
          & $R$ & $P(R)$ & $R$ & $P(R)$ & $R$ & $P(R)$ & $R$ & $P(R)$ \\
        \hline
        $R<0$ & $\pn{rc.dip13.range}$
          & $\pn{rc.one.pp.dip13.R}$ & $\pn{rc.one.pp.dip13.PR}$ & $\pn{rc.one.gi.dip13.R}$ & $\pn{rc.one.gi.dip13.PR}$
          & $\pn{rc.two.pp.dip13.R}$ & $\pn{rc.two.pp.dip13.PR}$ & $\pn{rc.two.gi.dip13.R}$ & $\pn{rc.two.gi.dip13.PR}$ \\
        $R>0$ & $\pn{rc.peak20.range}$
          & $\phantom{-}\pn{rc.one.pp.peak20.R}$ & $\pn{rc.one.pp.peak20.PR}$ & $\phantom{-}\pn{rc.one.gi.peak20.R}$ & $\pn{rc.one.gi.peak20.PR}$
          & $\phantom{-}\pn{rc.two.pp.peak20.R}$ & $\pn{rc.two.pp.peak20.PR}$ & $\phantom{-}\pn{rc.two.gi.peak20.R}$ & $\pn{rc.two.gi.peak20.PR}$ \\[2pt]
        $R<0$ & $\pn{rc.dip45.range}$
          & $\pn{rc.one.pp.dip45.R}$ & $\pn{rc.one.pp.dip45.PR}$ & $\pn{rc.one.gi.dip45.R}$ & $\pn{rc.one.gi.dip45.PR}$
          & $\pn{rc.two.pp.dip45.R}$ & $\pn{rc.two.pp.dip45.PR}$ & $\pn{rc.two.gi.dip45.R}$ & $\pn{rc.two.gi.dip45.PR}$ \\
        $R>0$ & $\pn{rc.peak60.range}$
          & $\phantom{-}\pn{rc.one.pp.peak60.R}$ & $\pn{rc.one.pp.peak60.PR}$ & $\phantom{-}\pn{rc.one.gi.peak60.R}$ & $\pn{rc.one.gi.peak60.PR}$
          & $\phantom{-}\pn{rc.two.pp.peak60.R}$ & $\pn{rc.two.pp.peak60.PR}$ & $\phantom{-}\pn{rc.two.gi.peak60.R}$ & $\pn{rc.two.gi.peak60.PR}$ \\[2pt]
        \hline
        \noalign{\vskip 2pt}
        Condition & Mass intervals [$\Msun$]
          & $C$ & $P(C)$ & $C$ & $P(C)$ & $C$ & $P(C)$ & $C$ & $P(C)$ \\
        \hline
        $C>0$ & $\pn{rc.peak20.range};\,\pn{rc.dip13.range}$
          & $\phantom{-}\pn{rc.one.pp.c20.C}$ & $\pn{rc.one.pp.c20.PC}$ & $\phantom{-}\pn{rc.one.gi.c20.C}$ & $\pn{rc.one.gi.c20.PC}$
          & $\phantom{-}\pn{rc.two.pp.c20.C}$ & $\pn{rc.two.pp.c20.PC}$ & $\phantom{-}\pn{rc.two.gi.c20.C}$ & $\pn{rc.two.gi.c20.PC}$ \\
        $C>0$ & $\pn{rc.peak60.range};\,\pn{rc.dip45.range}$
          & $\phantom{-}\pn{rc.one.pp.c60.C}$ & $\pn{rc.one.pp.c60.PC}$ & $\phantom{-}\pn{rc.one.gi.c60.C}$ & $\pn{rc.one.gi.c60.PC}$
          & $\phantom{-}\pn{rc.two.pp.c60.C}$ & $\pn{rc.two.pp.c60.PC}$ & $\phantom{-}\pn{rc.two.gi.c60.C}$ & $\pn{rc.two.gi.c60.PC}$ \\
        \hline\hline
    \end{tabular}
    \caption{Posterior medians and 90\% credible intervals for the ratio $R$ between our inferred distributions and the \Default \ac{BBH}~\citep{LIGOScientific:2026ctl} distribution at selected mass intervals (top) and contrasts $C$ (bottom) between two mass ranges; see Tab.~\ref{tab:stats-definitions} for their definitions.
    We also report the posterior probabilities $P$ that each statistic satisfies the inequality in the first column.
    }
    \label{tab:rs-and-cs}
\end{table*}

The first statistic, $R([a,b])$, compares the fraction of binaries in the mass interval $m_1\in[a,b]$ between our mixture models and the \Default model.
A positive (negative) $R$ indicates a larger (smaller) fraction of binaries within this interval than inferred by $p_{\mathrm{LVK}}(m_1)$.
\emph{We generally find weaker support for the residual features with \oneparpeak than with \twoparpeaks in all mass intervals.}
For brevity, we quote numerical values only for \twoparpeaks; the results for both variants are reported in Tab.~\ref{tab:rs-and-cs}.

In the $13\,\Msun$ interval, we find $R<0$ in $\pn{rc.two.pp.dip13.PR}$ ($\pn{rc.two.gi.dip13.PR}$) of posterior draws.
In contrast, in the $20\,\Msun$ interval, we find $R>0$ with a probability of $\pn{rc.two.pp.peak20.PR}$ ($\pn{rc.two.gi.peak20.PR}$).
We find similar behavior at higher masses:  in the $45\,\Msun$ interval, $R$ is negative in $\pn{rc.two.pp.dip45.PR}$ ($\pn{rc.two.gi.dip45.PR}$) of posterior draws, while in the $60\,\Msun$ interval $R$ is positive in $\pn{rc.two.pp.peak60.PR}$ ($\pn{rc.two.gi.peak60.PR}$).

Both the $20\,\Msun$ and $60\,\Msun$ intervals, where we find hints of a larger fraction of binaries in our mixture models relative to the \Default model, are preceded by mass intervals (near $13\,\Msun$ and $45\,\Msun$, respectively) where we instead infer a smaller fraction.
We therefore introduce our second statistic, the contrast $C([a,b];[c,d])\equiv R([a,b])-R([c,d])$, between two neighboring mass intervals, $m_1\in[a,b]$ and $m_1\in[c,d]$.
While $R$ quantifies differences within individual intervals, $C$ compares how binaries are distributed between the two mass ranges with respect to $p_\mathrm{LVK}(m_1)$.
We note that $C>0$ does not necessarily imply the existence of a dip or a peak in $p(m_1)$, which motivates our analysis in Sec.~\ref{sec:feature-loc}.

Over $[a,b]=\pn{rc.peak20.range}\,\Msun$ and $[c,d]=\pn{rc.dip13.range}\,\Msun$, which surround the $20\,\Msun$ and $13\,\Msun$ features respectively, we find $C>0$ in $\pn{rc.two.pp.c20.PC}$ ($\pn{rc.two.gi.c20.PC}$) of posterior draws.
For both mixture models, we find stronger support for the residual features when we consider how $p(m_1)$ varies between the two intervals rather than within each interval individually.
Across the mass range spanning both features, the \Default model is dominated by a power-law component that tends to predict a higher probability density near $13\,\Msun$ and a lower probability density near $20\,\Msun$ relative to our mixture models.
\emph{Our results point to structure within $m_1 \in \pn{rc.low.range}\,\Msun$ that is not captured by the power-law prescription of the \Default model.}

For $[a,b]=\pn{rc.peak60.range}\,\Msun$ and $[c,d]=\pn{rc.dip45.range}\,\Msun$, surrounding $60\,\Msun$ and $45\,\Msun$, respectively, we find $C>0$ in $\pn{rc.two.pp.c60.PC}$ ($\pn{rc.two.gi.c60.PC}$) of posterior draws.
As at lower masses, these probabilities are higher than those of $R>0$ and $R<0$ in each mass range alone.
\emph{Our results suggest that the primary-mass distribution above $\sim40\,\Msun$ exhibits additional structure beyond that captured by the steep power law of the \Default model.}

\subsection{Morphology and location of the \texorpdfstring{$20\,\Msun$}{20 solar mass} and \texorpdfstring{$60\,\Msun$}{60 solar mass} features}\label{sec:feature-loc}

In the previous subsection, we compared our inferred distributions to the \Default model, both at individual masses and over selected mass intervals, and found support for residual structure not captured by the parametric description of $p_{\mathrm{LVK}}(m_1)$.
However, these residual features may not necessarily correspond to peaks or dips in $p(m_1)$ itself.
In this subsection, we quantify the support for local maxima and minima in $p(m_1)$ inferred with our two mixture models and constrain their locations.

We calculate the derivative $\mathrm{d}\ln p(m_1)/\mathrm{d}\ln m_1$ for each posterior draw, motivated by the analysis of~\cite{Ng:2020qpk} (see App.~\ref{app:derivatives} for details).
Since the locations of the features may vary across posterior draws, we search for changes in the sign of the derivative within mass intervals around a candidate peak or dip.
We then calculate the fraction of posterior draws where a minimum/maximum is identified within each mass interval and estimate the location of each feature using only these draws.

\emph{All models presented in this work recover a dip near $13\,\Msun$ and a peak near $20\,\Msun$ with remarkably consistent locations, and these features are found in the vast majority of posterior draws.}
With \oneparpeak, $\pn{k8.one.pp.dip13.P}$ ($\pn{k8.one.gi.dip13.P}$) of posterior draws exhibit a local minimum at $\pn{k8.one.pp.dip13.loc}\,\Msun$ ($\pn{k8.one.gi.dip13.loc}\,\Msun$), and $\pn{k8.one.pp.peak20.P}$ ($\pn{k8.one.gi.peak20.P}$) exhibit a local maximum at $\pn{k8.one.pp.peak20.loc}\,\Msun$ ($\pn{k8.one.gi.peak20.loc}\,\Msun$).
With \twoparpeaks, the dip and peak are found in $\pn{k8.two.pp.dip13.P}$ ($\pn{k8.two.gi.dip13.P}$) and $\pn{k8.two.pp.peak20.P}$ ($\pn{k8.two.gi.peak20.P}$) of posterior draws, respectively, yielding $\pn{k8.two.pp.dip13.loc}\,\Msun$ ($\pn{k8.two.gi.dip13.loc}\,\Msun$) for the dip and $\pn{k8.two.pp.peak20.loc}\,\Msun$ ($\pn{k8.two.gi.peak20.loc}\,\Msun$) for the peak. 
We report these values in Tab.~\ref{tab:derivatives-with-k}, where we also show that the inferred locations are robust to the width of the interval over which we calculate the derivative of $p(m_1)$. 

At higher masses, we identify a local maximum near $60\,\Msun$ in only $\pn{k8.one.pp.peak60.P}$ ($\pn{k8.one.gi.peak60.P}$) of posterior draws with \oneparpeak.
With \twoparpeaks, where the continuum reveals a more pronounced feature, these fractions increase to $\pn{k8.two.pp.peak60.P}$ ($\pn{k8.two.gi.peak60.P}$). \emph{Among the \twoparpeaks posterior draws that exhibit a local maximum, we again infer remarkably consistent peak locations with our two mixture models:} $\pn{k8.two.pp.peak60.loc}\,\Msun$ ($\pn{k8.two.gi.peak60.loc}\,\Msun$).
Thus, despite the support for additional structure relative to \Default \ac{BBH} (Sec.~\ref{sec:comparison-gwtc5}), particularly with \twoparpeaks, the morphology of the feature near $60\,\Msun$ remains uncertain.

\section{Discussion}

All of our analyses naturally recover the global peak in the primary mass distribution at \(10\,\Msun\)~\citep{Tiwari:2020otp,Edelman:2021zkw,LIGOScientific:2025pvj,LIGOScientific:2026ctl} and a peak or feature at \(30\,\Msun\) (see App.~\ref{app:30-Msun}).
The proposed formation channels of \acp{BBH} at these masses have been extensively studied in the literature (in the \(10\,\Msun\) regime, see e.g.,~\cite{Belczynski:2017gds,Giacobbo:2018etu,Wiktorowicz:2019dil}
and in the \(30\,\Msun\) regime, see e.g.,~\cite{Mandel:2015qlu,Marchant:2016wow,2020A&A...641A..86H,Sharpe:2024jpr,Antonini:2022vib,Rodriguez:2018pss,Mapelli:2021gyv}).
Therefore, in this section, we focus on the astrophysical interpretations of the structure present in the \(m_1 \in \pn{rc.low.range}\,\Msun\) and \(m_1 \in \pn{rc.high.range}\,\Msun\) intervals of our inferred primary mass distributions.

\begin{figure*}
\centering
\includegraphics[width=\linewidth]{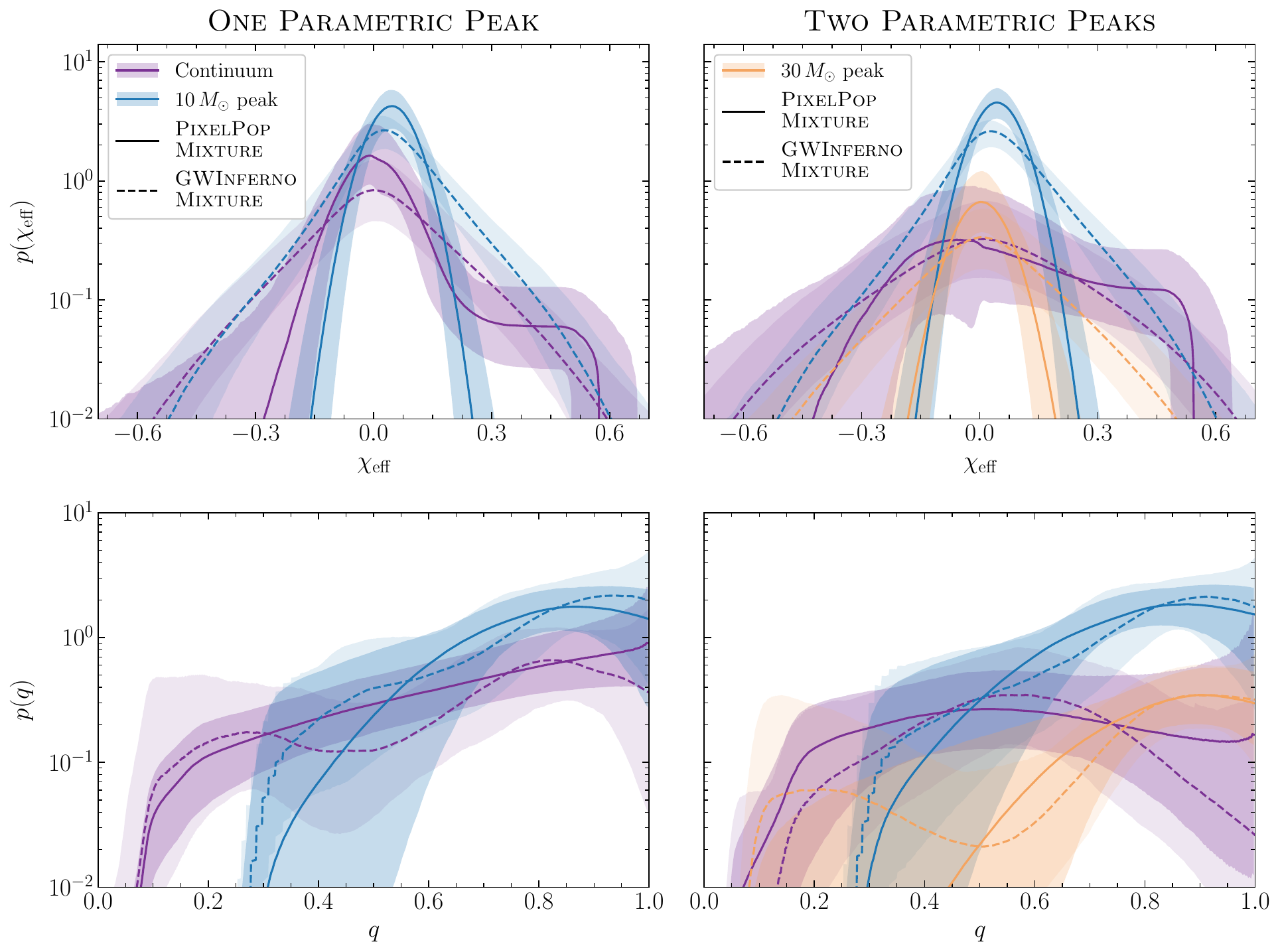}
\caption{Inferred effective spin (top) and mass ratio distributions (bottom) for the \oneparpeak (left) and \twoparpeaks (right) variants of \PPMixture (solid) and \GwinfMixture (dashed). 
The effective spin distributions of \GwinfMixture shown are sampled from the inferred spin component distributions. 
The component spin distributions of \GwinfMixture set a prior on the smoothing scale, resulting in broader effective spin distributions than the strongly modeled effective spin distributions used in \PPMixture.
}
\label{fig:q-chieff-ppd}
\end{figure*}

In Figure~\ref{fig:q-chieff-ppd}, we show the inferred mass ratio and \chieff distributions of each component of our mixture models.
We find that the \(q\) distribution of the \oneparpeak's continuum is consistent with a peak at \(q\sim1\), and the \(\chieff\) distribution is broader than that of the \(10\,\Msun\) component.
When modeling the \(30\,\Msun\) feature as a separate component in \twoparpeaks, the continuum \(q\) distribution does not have a strong preference for equal masses, and the \(\chieff\) distribution is broader than that of both the \(10\,\Msun\) and \(30\,\Msun\) components.

The features near \(20\,\Msun\) and \(60\,\Msun\) of the continuum \(m_1\) distribution, together with the continuum \(q\) and \(\chieff\) distributions, are consistent with a contribution from hierarchical mergers. 
In this scenario, \ac{2G} \ac{BH} remnants of \ac{1G} \ac{BBH} mergers that are retained in their host clusters may participate in subsequent mergers, with typical \ac{1G}+\ac{2G} mass ratio distributions peaking near \(q\sim0.5\) and effective spin distributions that are broader than that of \ac{1G}+\ac{1G} mergers~\citep{Gerosa:2017kvu,Gerosa:2021mno,Rodriguez:2019huv,Tong:2025wpz,Antonini:2025ilj,Ginat:2026awh}.
Phenomenologically motivated models that are consistent with hierarchical merger signatures in stellar clusters have suggested a subpopulation of such events~\citep{Kimball:2020qyd,Li:2023yyt,Tong:2025xir,Ray:2026qer,Farah:2026jlc,Plunkett:2026pxt,Flanagan:2026ayy,Zeeshan:2026mpr,OShaughnessy:2026xrd,Li:2026iae},
which may also be responsible for the \(q-\chieff\) correlation~\citep{Callister:2021fpo,Adamcewicz:2022hce,Adamcewicz:2023mov,Heinzel:2023hlb,Heinzel:2024hva,Li:2025rhu,Vijaykumar:2026zjy}. Hierarchical mergers may also occur in nuclear star clusters via mass segregation~\citep{Tagawa:2020dxe} and in \ac{AGN} disks via migration traps~\citep{Antonini:2016gqe,Mckernan:2017ssq,McKernan:2019beu,Stone:2016wzz,Tagawa:2019osr,Tagawa:2021ofj,Bartos_2017,Yang:2020lhq,McKernan:2024kpr,Cook:2024ajp,Delfavero:2024fcc}.
Interactions with gas in \ac{AGN} disks can result in \acp{BBH} with preferentially aligned spins and positive $\chieff$~\citep{Li:2025rhu,Li:2025iux,Wang:2025nhf,Rinaldi:2026nyb,Alvarez-Lopez:2026ymo,Bartos:2026xlt,Padhyegurjar:2026scg}.

We find support for a dip in the \(13\,\Msun\) regime relative to \(20\,\Msun\) (Sec.~\ref{sec:comparison-gwtc5}), consistent with other studies that find a transition or peak near \(15\,\Msun\)~\citep{Tong:2025xir,Plunkett:2026pxt,Alvarez-Lopez:2026ymo,Flanagan:2026btu}.
Studies that attribute the \(10\,\Msun\) peak to a subpopulation of failed supernovae~\citep{Disberg:2023gel}, or to a subpopulation of progenitors whose core compactness is dependent on envelope removal of binary stripped stars ~\citep{Schneider:2023mxe} also suggest a dip past the \(10\,\Msun\) peak~\citep{Legred:2026oiz}, where mergers that populate past this gap may originate from hierarchical mergers~\citep{Galaudage:2024meo,Galaudage:2026opk}.
Additionally, super-Eddington accretion~\citep{vanSon:2020zbk} and mass ratio reversal processes~\citep{Mould:2022xeu,Broekgaarden:2022nst,Olejak:2024qxr,Godfrey:2026pbc} that preferentially produce unequal BBH masses may also contribute to the \ac{BBH} population near $20\,\Msun$.
However, since we assume the continuum is described by a single mass ratio and effective spin distribution, we do not distinguish whether the $20\,\Msun$ and $60\,\Msun$ features are associated with distinct mass ratio or spin morphologies.

The structure near \(60\,\Msun\) is suggestive of a plateau-like feature rather than a peak (Sec.~\ref{sec:feature-loc}; see also~\cite{DeRenzis:2026hcp}).
Paired with a deficit near \(45\,\Msun\) (Sec.~\ref{sec:comparison-gwtc5}), this plateau-like feature is consistent with the predicted lower edge of the (pulsational) \ac{PISN} mass gap near \(45\,\Msun\)~\citep{Woosley:2016hmi,Spera:2017fyx,Woosley:2021xba,Olejak:2022zee,Antonini:2022vib} and a contribution from cluster hierarchical mergers that populate past the (pulsational) \ac{PISN} mass gap~\citep{Antonini:2024het}.

This \emph{Letter} adds to a growing body of literature focusing on the existence of a subpopulation of BBHs consistent with hierarchical mergers, though other formation scenarios may be at play. 
Although the assumptions underlying the data-driven \PixelPop and \Gwinferno models are substantially different, we find strong agreement between our inferred primary mass distributions across the majority of the mass regime considered. This bolsters our confidence that our results are not driven by the models, but born out of the data. In fact, while finalizing this work, we became aware of three independent analyses~\citep{Heinzel:2026bqm,Callister:2026llp,Dent:2026bmy} that also analyze \ac{GWTC-5} data with flexible models and report findings consistent with ours.

With larger catalog sizes and data-driven approaches to describe the primary mass distribution of the binary black hole population, we expect to further constrain and better characterize the morphology, amplitude and astrophysical origin of these features.

\clearpage
\section*{Acknowledgments}
We thank Cailin Plunkett, Noah Wolfe, Simona Miller, Jack Heinzel, Thomas Dent, Barry Ginat, Muhammad Zeeshan, Thomas Callister, Colm Talbot, Suvodip Mukherjee, Sharan Banagiri, Shanika Galaudage, and Isobel Romero-Shaw for helpful discussions. 
We thank Matt Mould for insightful discussions and the review of models used by \Gwinferno.
We thank April Cheng for serving as our internal LVK reviewer.
S.A.-L. is supported by the Andrei Sakharov Physics Fellowship Fund at MIT. 
S.A.-L. and S.V. are partly supported by NSF grant No. PHY-2045740.
B.F. and I.J.R. acknowledge support from the National Science Foundation under grant PHY-2146528.
The authors are grateful for computational resources provided by the LIGO Laboratory and supported by National Science Foundation Grants PHY-0757058 and PHY-0823459.
This work benefited from access to the University of Oregon high performance computer, Talapas.
The hyperposterior samples produced for our analyses will be made available at the time of publication.
This research has made use of data or software obtained from the Gravitational Wave Open Science Center (gwosc.org), a service of the LIGO Scientific Collaboration, the Virgo Collaboration, and KAGRA,
and is based upon work supported by NSF's LIGO Laboratory, which is a major facility fully funded by the National Science Foundation.

\appendix

\section{Model details}\label{app:model-details}

We analyze 259 events from \acs{GWTC-5} with false-alarm rates below $1\,\mathrm{yr}^{-1}$~\citep{LIGOScientific:2026wfs}, using the individual-event posterior samples publicly released by the \acs{LVK} collaboration~\citep{ligo_scientific_collaboration_and_virgo_2022_6513631,ligo_scientific_collaboration_and_virgo_2023_8177023,ligo_scientific_collaboration_and_virgo_2026_20275769,ligo_scientific_collaboration_and_virgo_2026_20348005,ligo_scientific_collaboration_and_virgo_2026_20348006}. For events in \acs{GWTC-3} and earlier catalogs, we use posterior samples generated with the \textsc{IMRPhenomXPHM} waveform model~\citep{Pratten:2020ceb}.
For events in \acs{GWTC-4} and \acs{GWTC-5}, we use \textsc{NRSur7dq4} samples when available and \textsc{IMRPhenomXPHM-SpinTaylor} samples otherwise.
Although our waveform choices differ slightly from those adopted in some of the analyses in~\citet{LIGOScientific:2026wfs}, they increase the number of posterior samples per event from 1993 to 6913, reducing the parameter-estimation contribution to the log-likelihood variance~\citep{Vitale-Salvatore:inprep}.

We infer population properties using the standard hierarchical Bayesian framework for gravitational-wave population inference~\citep{Mandel:2018mve,Thrane:2018qnx,Vitale:2020aaz,Essick:2023upv}.
To account for selection effects, we use sensitivity estimates for \ac{BBH} systems from a simulation campaign spanning the first observing run (O1) through the second part of the fourth observing run (O4b)~\citep{Essick:2025zed,ligo_scientific_collaboration_2026_19500052}.
We evaluate the population likelihood using Monte Carlo integration and limit the variance of the log-likelihood estimate to be less than one during inference~\citep{Tiwari:2017ndi,Essick:2022ojx,Talbot:2023pex,Heinzel:2025ogf}.

\subsection{Details about \PPMixture and \GwinfMixture}

In this \emph{Letter}, we consider two mixture models that combine parametric and agnostic components to infer the \ac{BBH} primary-mass distribution: \PPMixture~\citep{Alvarez-Lopez:inprep}, which uses \PixelPop~\citep{Heinzel:2024hva} to describe the flexible continuum, and \GwinfMixture~\citep{Edelman:2021zkw,Edelman:2022ydv,Godfrey:2023oxb}, which instead uses B-splines.

\begin{table*}[t]
    \centering
    \small
    \setlength{\tabcolsep}{6pt}
    \renewcommand{\arraystretch}{1.3}
    \begin{tabular}{clcc}
        \hline\hline
        \textbf{Parameter} & \textbf{Description} 
        & \textbf{\PPMixture} & \textbf{\GwinfMixture} \\
        \hline
        $\mu_1$ & Location of the first peak 
        & $\mathcal{U}(8,12)$ & $\mathcal{N}_{[\ln7,\ln15]}(\ln10,\ln5)$ \\

        $\sigma_1$ & Width of the first peak 
        & $\mathcal{U}(0.01,2)$ & $\mathcal{N}_{[0.04,0.2]}(0,0.2)$ \\

        $\mu_2$ & Location of the second peak 
        & $\mathcal{U}(25,40)$ & $\mathcal{N}_{[\ln28,\ln40]}(\ln35,\ln5)$ \\

        $\sigma_2$ & Width of the second peak 
        & $\mathcal{U}(0.01,10)$ & $\mathcal{N}_{[0.04,0.3]}(0,0.2)$ \\

        $\xi_c, \lambda_i$ & \PPMixture mixing fractions 
        & $\mathcal{U}(0,1)$ & -- \\

        $\xi_c, \xi_i$ & \GwinfMixture mixing fractions 
        & -- & $\mathrm{Dir}(\boldsymbol{\alpha}=(1,1,1))$ \\
        \hline\hline
    \end{tabular}
    \caption{Summary of the model parameters and priors for the primary-mass parametric component of \PPMixture and \GwinfMixture.
    In the \oneparpeak variant, we do not sample the parameters of the Gaussian describing the $\sim30\,\Msun$ feature: $\mu_2,\sigma_2$.
    \PPMixture models the peaks as linear-Gaussians, whereas \GwinfMixture models the peaks as log-Gaussians.}
    \label{tab:peak-parameters}
\end{table*}

While the philosophy behind the two mixture models is similar, their modeling assumptions and implementations differ substantially.
For the parametric peaks in the primary-mass distribution, \PPMixture uses Gaussians in $m_1$ and \GwinfMixture uses Gaussians in $\ln m_1$, with different priors on their parameters (see Tab.~\ref{tab:peak-parameters}).
The descriptions of the other source parameters also differ: \PPMixture uses parametric models for mass ratio, effective spin, and redshift, whereas \GwinfMixture uses B-splines for mass ratio and the component spins, and a modulated power law for the redshift evolution.
We describe the modeling choices adopted for each mixture model in detail below.

\subsubsection{The \PPMixture model}

For \PPMixture, we write the joint distribution of primary mass, mass ratio, and effective spin as

\begin{widetext}
\begin{equation}\label{eq:pp-mixture}
  p_{\mathrm{mix}}^{\mathrm{PP}}(m_1,q,\chieff) =
  \xi_c\,p_{\mathrm{PP}}(m_1)\,
  p_{\mathrm{c}}(q\,|\,m_1)\,p_{\mathrm{c}}(\chieff) +
  (1-\xi_c)\sum_{i=1}^{N_{\mathrm{p}}}
  \lambda_i\,p_{{\mathrm{peak}},i}(m_1)\,p_{i}(q\,|\,m_1)\,p_{i}(\chieff),
\end{equation}
\end{widetext}

where $\xi_c$ is the fraction of binaries in the \PixelPop component and $\lambda_i$ are the relative weights of the $N_{\mathrm{p}}$ parametric peaks, with $\sum_i \lambda_i = 1$.
For \oneparpeak, $N_{\rm p}=1$ and $\lambda_1=1$; for \twoparpeaks, $N_{\rm p}=2$.

We describe the primary-mass continuum using one-dimensional \PixelPop with 1000 bins uniformly spaced in $\ln m_1$ over $m_1\in[3,300]\,\Msun$.
As in~\citet{Alvarez-Lopez:2026ymo}, we use a modified implementation of \PixelPop that infers a normalized probability density rather than the merger rate in each bin (see~\cite{Alvarez-Lopez:inprep}), which allows us to mix the \PixelPop component with normalized parametric components.
We separately infer the overall merger-rate scale.
We take the \ac{ICAR} limit to improve computational efficiency~\citep{Alvarez-Lopez:2025ltt,LIGOScientific:2026ctl} and, following~\citet{Wolfe:2026dcq}, marginalize over the coupling parameter between bins, $\ln\sigma$, which controls the smoothness of the field.

\begin{table}[t]
\centering
\begin{tabular}{lll}
\hline\hline
\multicolumn{1}{c}{\textbf{Symbol}} &
\multicolumn{1}{c}{\textbf{Description}} &
\multicolumn{1}{c}{\textbf{Prior}} \\
\hline
\multicolumn{3}{c}{\textbf{Parametric peaks: $q$ and $\chieff$ parameters}} \\
\hline
$\mu_{q,i}$ & Location of $q$ Gaussian & $\mathcal{U}(0,1)$ \\
$\sigma_{q,i}$ & Width of $q$ Gaussian & $\mathcal{U}(0.01,1)$ \\
$\mu_{\chi_{\rm eff},i}$ & Location of $\chieff$ Gaussian & $\mathcal{U}(-1,1)$ \\
$\sigma_{\chi_{\rm eff},i}$ & Width of $\chieff$ Gaussian & $\mathcal{U}(0.005,1)$ \\
\hline
\multicolumn{3}{c}{\textbf{\PixelPop component: $\chieff$ parameters}} \\
\hline
$\mu_{\chi_{\rm eff}}$ & Location of Gaussian & $\mathcal{U}(-0.2,0.2)$ \\
$\sigma_{\chi_{\rm eff}}$ & Width of Gaussian & $\mathcal{U}(0.005,0.15)$ \\
$\chi_{\rm eff}^{\max}$ & Right edge of positive uniform & $\mathcal{U}(0.05,1)$ \\
$\chi_{\rm eff}^{\min}$ & Left edge of negative uniform & $\mathcal{U}(-1,-0.05)$ \\
$\xi_G$ & Gaussian fraction & $\mathcal{U}(0,1)$ \\
$\xi_U^+$ & Positive uniform fraction & $\mathcal{U}(0,1)$ \\
\hline
\noalign{\vskip 3pt}
\multicolumn{3}{c}{\shortstack{
    \textbf{\PixelPop component: $q$ parameters} \\
    \textbf{(\oneparpeak)}
}} \\
\hline
$\mu_{q,a}$ & Location of first Gaussian & $\mathcal{U}(0,1)$ \\
$\Delta\mu_q$ & Separation of locations & $\mathcal{U}(0,1)$ \\
$\sigma_{q,a}$ & Width of first Gaussian & $\mathcal{U}(0.01,1)$ \\
$\sigma_{q,b}$ & Width of second Gaussian & $\mathcal{U}(0.01,1)$ \\
$\xi_q$ & First Gaussian fraction & $\mathcal{U}(0,1)$ \\
\hline
\noalign{\vskip 3pt}
\multicolumn{3}{c}{\shortstack{
    \textbf{\PixelPop component: $q$ parameters} \\
    \textbf{(\twoparpeaks)}
}} \\
\hline
$\mu_{q,c}$ & Location of Gaussian & $\mathcal{U}(0,1)$ \\
$\sigma_{q,c}$ & Width of Gaussian & $\mathcal{U}(0.01,1)$ \\
\hline\hline
\end{tabular}
\caption{Priors on the parameters of the mass-ratio and
effective-spin distributions of \PPMixture.
Each parametric peak has its own set of parameters,
with $i=1$ for \oneparpeak and $i=1,2$ for \twoparpeaks.
The effective-spin prescription for the \PixelPop continuum is
the same in both variants. 
For the mass-ratio distribution of the continuum in
\oneparpeak, the location of the second Gaussian is
given by $\mu_{q,b}=\mu_{q,a}+\Delta\mu_q$.}
\label{tab:pp-q-spin-priors}
\end{table}

We describe each parametric peak, $p_{{\mathrm{peak}},i}(m_1)$, with a Gaussian in $m_1$.
To avoid degeneracies between the peaks, we restrict the means of the $10\,\Msun$ and $30\,\Msun$ components to $[8,12]\,\Msun$ and $[25,40]\,\Msun$, respectively.
The priors on the parameters of the primary-mass peaks and the mixing fractions are given in Tab.~\ref{tab:peak-parameters}.

Each component of the \PPMixture model has its own effective-spin and mass-ratio distributions.
For each parametric peak, we model $p_i(q|m_1)$ with a Gaussian.
For the \PixelPop continuum, $p_c(q|m_1)$, we use a Gaussian mass-ratio distribution in the \twoparpeaks variant and a mixture of two Gaussians in \oneparpeak.
The latter allows for potential differences between the mass-ratio distribution of binaries near $30\,\Msun$ and that of the rest of the continuum.
We truncate all mass-ratio distributions such that $m_2 \geq 3\,\Msun$.

We model the effective-spin distributions of the parametric peaks, $p_i(\chieff)$, with Gaussians.
For the continuum, $p_c(\chieff)$, we use a mass-independent \gtwou model, which consists of a Gaussian bulk and two half-uniform components on either side of $\chieff=0$.
The inner edges of each uniform component are smoothed over a scale of $\Delta \chieff = 0.01$.
We use the Gaussian component to describe the bulk of the $\chieff$ distribution, while allowing for additional, potentially asymmetric structure with the two half-uniform components~\citep[e.g.,][]{Alvarez-Lopez:2026ymo,Flanagan:2026btu}.
We restrict the priors on the mean and width of the Gaussian to avoid degeneracies with the uniform components.
The priors on the parameters of the mass-ratio and effective-spin distributions, for both the parametric peaks and the \PixelPop component, are given in Tab.~\ref{tab:pp-q-spin-priors}.

We infer the \ac{BBH} merger rate $\mathcal{R}(m_1,q,\chieff;z)
= R_0\,(1+z)^\kappa\, p_{\rm mix}^{\rm PP}(m_1,q,\chieff)$, where the redshift distribution evolves as a powerlaw with index $\kappa$~\citep{Fishbach:2018edt} and $R_0$ is the overall merger-rate scale.

\subsubsection{The \GwinfMixture model}

The full \GwinfMixture model is given by
\begin{widetext}
\begin{equation}\label{eq:bspline-mixture}
\begin{aligned}
    p_\mathrm{mix}^\mathrm{GWI}(z,m_1,q,a_1,a_2,\cos\theta_1,\cos\theta_2)&=p(z)\left[\xi_cp_c(m_1)p_c(q|m_1)p_c(a_1)p_c(a_2)p_c(\cos\theta_1)p_c(\cos\theta_2)\vphantom{\sum_{i=1}^{N_p}}\right. \\
    &\left.+\sum_{i=1}^{N_p}\xi_ip_{\mathrm{peak},i}(m_1)p_i(q|m_1)p_i(a_1)p_i(a_2)p_i(\cos\theta_1)p_i(\cos\theta_2)\right],
\end{aligned}
\end{equation}
\end{widetext}
where \(\xi_c,\,\xi_i\) are the fractions of binaries in the continuum and peaks of the \GwinfMixture, respectively.
With the exception of the shared redshift distribution and the peaks in the primary mass distribution, every distribution is modeled with cubic B-splines.
\GwinfMixture models the component spins of the binary as independent and identically distributed (IID).
For \oneparpeak, \(N_\mathrm{p}=1\); for \twoparpeaks, \(N_\mathrm{p}=2\).

Each peak is modeled with a log-Gaussian in \(m_1\), where the log-means \(\ln(M/M_\odot)\) of the \(10\,M_\odot\) and \(30\,M_\odot\) peaks are constrained to \([\ln7,\ln15]\) and \([\ln28,\ln40]\) respectively.

The shared redshift distribution follows a modulated power-law distribution (in linear \(z\)) as in~\cite{Edelman:2022ydv}:
\[
p(z)=\frac{dV_c}{dz}(1+z)^{\kappa-1}\exp\mathcal{B}(z),
\]
where \(dV_c\) denotes the differential co-moving volume and \(\mathcal{B}(z)\) denotes a B-spline.

\section{The \texorpdfstring{$30\,\mathrm{M}_\odot$}{30 solar-mass} feature of the primary-mass distribution}\label{app:30-Msun}

In Fig.~\ref{fig:m1-ppd}, the presence of a peak appears to be reduced when modeling the $30\,\Msun$ feature as a separate component in the mixture model.
In this section, we discuss this feature in light of the analyses done in Sec.~\ref{sec:comparison-gwtc5} and Sec.~\ref{sec:feature-loc}.

As shown in Fig.~\ref{fig:m1-ratio}, relative to \ac{GWTC-5}, we find hints of a more pronounced feature near $30\,\Msun$ than inferred with the \Default model with \oneparpeak.
Both mixture models favor a lower probability density than $p_{\mathrm{LVK}}(m_1)$ between the $\sim20\,\Msun$ and $\sim30\,\Msun$ features, while near $35\,\Msun$ we find $r>0$ in $\pn{r35.one.pp.P}$ ($\pn{r35.one.gi.P}$) of posterior draws.
With \twoparpeaks, this probability decreases to $\pn{r35.two.pp.P}$ ($\pn{r35.two.gi.P}$), suggesting that the inferred shape of the $\sim30\,\Msun$ feature is sensitive to our modeling choices.

Consistent with Fig.~\ref{fig:m1-ratio}, we find that the morphology of the structure near $30\,\Msun$ depends on the model.
With \oneparpeak, we identify a dip near $25\,\Msun$ and a peak near $30\,\Msun$ in $\pn{k8.one.pp.dip25.P}$ ($\pn{k8.one.gi.dip25.P}$) and $\pn{k8.one.pp.peak30.P}$ ($\pn{k8.one.gi.peak30.P}$) of posterior draws.
We infer locations of $\pn{k8.one.pp.dip25.loc}\,\Msun$ ($\pn{k8.one.gi.dip25.loc}\,\Msun$) for the dip and $\pn{k8.one.pp.peak30.loc}\,\Msun$ ($\pn{k8.one.gi.peak30.loc}\,\Msun$) for the peak.
With \twoparpeaks, these fractions decrease to {$\pn{k8.two.pp.dip25.P}$ ($\pn{k8.two.gi.dip25.P}$) and $\pn{k8.two.pp.peak30.P}$ ($\pn{k8.two.gi.peak30.P}$), respectively.

Support for a peak near $30\,\Msun$ is reduced when we model this feature parametrically with \twoparpeaks rather than as part of the continuum with \oneparpeak (Sec.~\ref{sec:comparison-gwtc5}).
The presence of a peak near \(30\,\Msun\) has consistently been shown to be sensitive to modeling assumptions across many studies, whether from the choice of pairing function~\citep{Farah:2023swu,Roy:2025ktr} or mixture model~\citep{Banagiri:2025dmy,Li:2024jzi,Li:2023yyt,Sridhar:2025kvi,Guttman:2026cnv,Ray:2026uur,Hussain:2026mxk}.
The reduced support for a peak in the \twoparpeaks variant may also be a result of likelihood precision~\citep{Talbot:2023pex}, finite catalog size~\citep{Corelli:2026thw}, variance introduced by the number of parameter estimation samples used~\citep{Vitale-Salvatore:inprep}, or a consequence of the curse of dimensionality when an additional component in the mixture model is added.
The shape of the primary mass distribution in this regime has continued to evolve as the size of the catalog increases~\citep{LIGOScientific:2025pvj,LIGOScientific:2026ctl}, and we expect this feature to be further resolved with future observations.

\section{Selection of mass intervals for the $R$ and $C$ statistics}\label{app:intervals-R-C}
In Sec.~\ref{sec:comparison-gwtc5}, we compute the statistics $R$ and $C$ (see Tab.~\ref{tab:stats-definitions}) to compare the primary-mass distributions inferred with our mixture models to that inferred with the \ac{GWTC-5} \Default \ac{BBH} model.
We evaluate these statistics over four mass intervals surrounding the residual features near $13\,\Msun$, $20\,\Msun$, $45\,\Msun$, and $60\,\Msun$.
Here, we describe our procedure for selecting these intervals.

We take the median $r(m_1)$ curves of our four analyses (\PPMixture and \GwinfMixture with the \oneparpeak and \twoparpeaks variants) from Fig.~\ref{fig:m1-ratio}, and average them to obtain $\bar{r}(m_1)$.
For each feature, we identify the mass $m_1^*$ at which $|\bar{r}(m_1)|$ is largest within a broad mass range (we consider $m_1 \in [11,16]\,\Msun$, $m_1\in[16,23]\,\Msun$, $m_1\in[40,55]\,\Msun$, and $m_1\in[55,75]\,\Msun$).
The resulting intervals do not depend on the choice of these ranges as long as they contain $m_1^*$.
We then define each interval as the full width at half maximum of $|\bar{r}(m_1)|$ around $m_1^*$ (see Tab.~\ref{tab:rs-and-cs} for the interval boundaries).

\section{Calculating the derivative of the primary-mass distribution}\label{app:derivatives}

\begin{figure*}
\centering
\includegraphics[width=\linewidth]{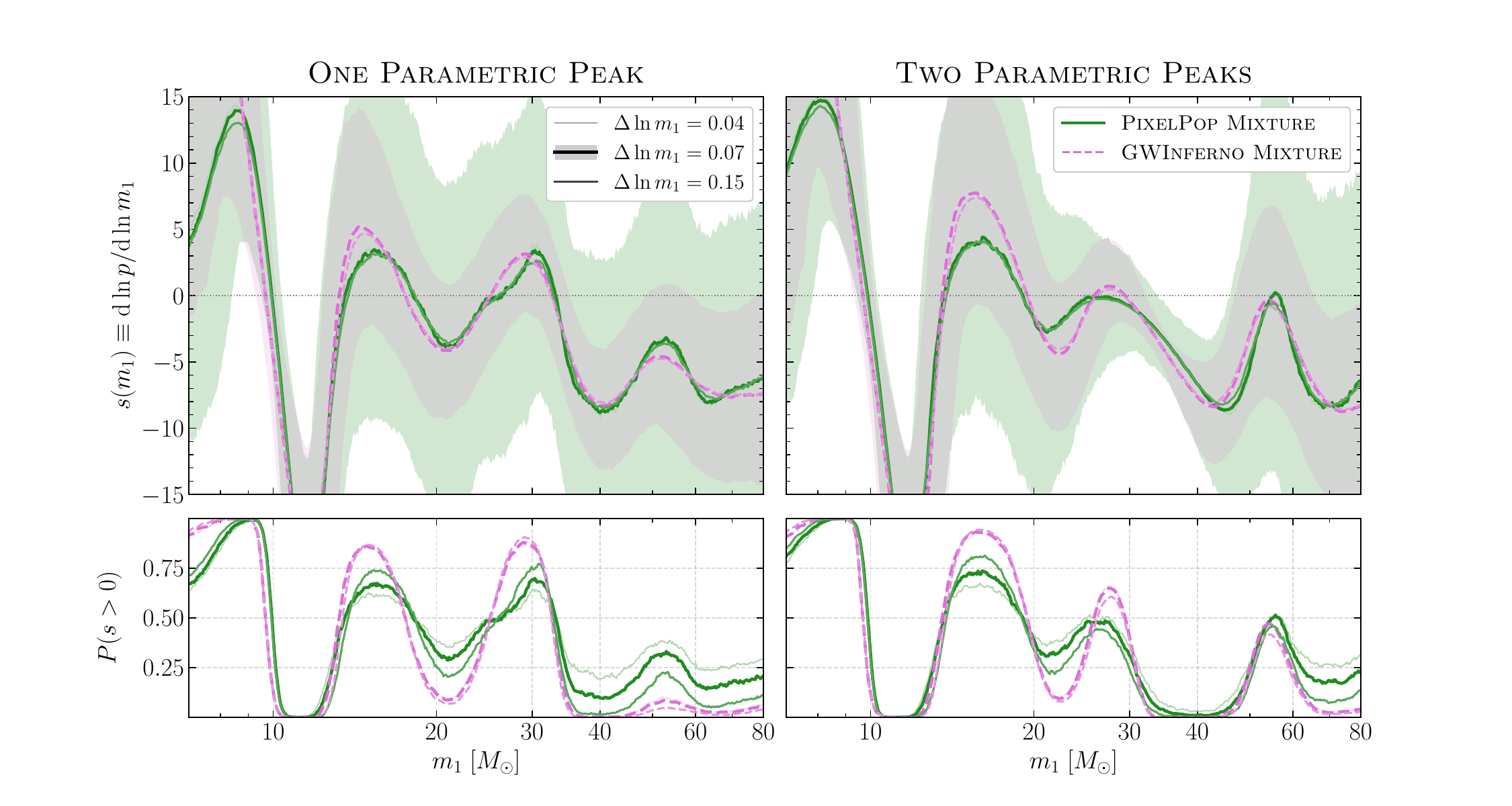}
\caption{
Top panels: Slope of the primary-mass distribution, $s(m_1)\equiv\mathrm{d}\ln p(m_1)/\mathrm{d}\ln m_1$, inferred with \PPMixture (green, solid) and \GwinfMixture (pink, dashed) for the \oneparpeak (left) and \twoparpeaks (right) variants.
We show the posterior medians for three choices of the interval over which we calculate the derivative, $\Delta\ln m_1\simeq0.04$, $0.07$, and $0.15$.
For clarity, we only show the $90\%$ credible intervals for $\Delta\ln m_1\simeq0.07$ (thicker lines), the value adopted in the main body of this \emph{Letter}.
Bottom panels: Corresponding posterior probabilities of a positive slope, $P(s>0)$, as a function of primary mass. 
}
\label{fig:m1-derivative}
\end{figure*}

To characterize the nature of the features recovered by our two models in both \oneparpeak and \twoparpeaks, we examine the slope of the primary-mass distribution, $s(m_1)\equiv \mathrm{d}\ln p(m_1)/\mathrm{d}\ln m_1$, across posterior realizations.
We compute the derivative over three intervals of width $\Delta\ln m_1\simeq0.04$, $0.07$, and $0.15$, spanning 8, 16, and 32 \PixelPop bins, respectively, and calculate the posterior probability that it is positive. 
Figure~\ref{fig:m1-derivative} shows the inferred derivatives (top panels) and the corresponding posterior probabilities of a positive slope, $P(s>0)$ (bottom panels), for \oneparpeak (left) and \twoparpeaks (right) as a function of mass.

For both mixture models, the median slopes are remarkably consistent across the three choices of $\Delta\ln m_1$.
As we increase $\Delta\ln m_1$, the derivative becomes less sensitive to small-scale fluctuations in individual posterior draws, particularly between neighboring \PixelPop bins.
However, calculating the derivative over too broad a mass range may also smooth out features in $p(m_1)$.
Throughout the main body of this \emph{Letter}, we adopt $\Delta\ln m_1\simeq0.07$ to reduce the effect of small-scale fluctuations without compromising our ability to resolve structure in $p(m_1)$.

While the bottom panels of Fig.~\ref{fig:m1-derivative} quantify the support for a positive slope at point values of $m_1$, the masses at which the slope changes sign may vary across posterior draws.
To account for the uncertainty in the locations of the features, we instead search for changes in the sign of the derivative within selected mass intervals, as described below.

\subsection{Identification and localization of peaks and dips}\label{app:derivatives-feature-location}

For each variant, we average the median $s(m_1)$ curves inferred with \PPMixture and \GwinfMixture in Fig.~\ref{fig:m1-derivative} for $\Delta\ln m_1\simeq0.07$ to obtain $\bar{s}(m_1)$.
We use the masses at which $\bar{s}(m_1)$ changes sign as a heuristic to define the mass ranges within which we search for peaks and dips in each hyperposterior draw.
Specifically, we search for a peak between two neighboring dips, and for a dip between two neighboring peaks, as identified from $\bar{s}(m_1)$.
Above the $\sim30\,\Msun$ feature, $\bar{s}(m_1)$ does not change sign
in either variant.
We therefore choose the mass interval $m_1\in[50,90]\,\Msun$ to search for a peak near $60\,\Msun$, and use $50\,\Msun$ as the upper boundary of the interval where we search for the peak near $30\,\Msun$.

This procedure yields five mass ranges for each variant, within which we search for a dip near $13\,\Msun$, a peak near $20\,\Msun$, a dip between the $20\,\Msun$ and $30\,\Msun$ features, and peaks near $30\,\Msun$ and $60\,\Msun$.
For \oneparpeak, these ranges are $m_1\in\pn{k8.one.dip13.range}\,\Msun$, $m_1\in\pn{k8.one.peak20.range}\,\Msun$, $m_1\in\pn{k8.one.dip25.range}\,\Msun$, $m_1\in\pn{k8.one.peak30.range}\,\Msun$, and $m_1\in\pn{k8.one.peak60.range}\,\Msun$, while for \twoparpeaks, they are $m_1\in\pn{k8.two.dip13.range}\,\Msun$, $m_1\in\pn{k8.two.peak20.range}\,\Msun$, $m_1\in\pn{k8.two.dip25.range}\,\Msun$, $m_1\in\pn{k8.two.peak30.range}\,\Msun$, and $m_1\in\pn{k8.two.peak60.range}\,\Msun$.

\begin{table*}[t]
\centering
\small
\setlength{\tabcolsep}{4pt}
\renewcommand{\arraystretch}{1.3}
\begin{tabular}{lccccccccc}
\hline\hline
& & \multicolumn{4}{c}{\textbf{\oneparpeak}}
  & \multicolumn{4}{c}{\textbf{\twoparpeaks}} \\
& & \multicolumn{2}{c}{\shortstack{\PixelPop\\Mixture}}
  & \multicolumn{2}{c}{\shortstack{\Gwinferno\\Mixture}}
  & \multicolumn{2}{c}{\shortstack{\PixelPop\\Mixture}}
  & \multicolumn{2}{c}{\shortstack{\Gwinferno\\Mixture}} \\
\hline
Feature & $\Delta\ln m_1$
& Location [$\mathrm{M}_\odot$] & $P$ & Location [$\mathrm{M}_\odot$] & $P$
& Location [$\mathrm{M}_\odot$] & $P$ & Location [$\mathrm{M}_\odot$]& $P$ \\
\hline
Dip near $13\,\Msun$
& 0.04
& $\pn{k4.one.pp.dip13.loc}$ & \pn{k4.one.pp.dip13.P}
& $\pn{k4.one.gi.dip13.loc}$ & \pn{k4.one.gi.dip13.P}
& $\pn{k4.two.pp.dip13.loc}$ & \pn{k4.two.pp.dip13.P}
& $\pn{k4.two.gi.dip13.loc}$ & \pn{k4.two.gi.dip13.P} \\
& \textbf{0.07}
& \boldmath $\pn{k8.one.pp.dip13.loc}$ & \textbf{\pn{k8.one.pp.dip13.P}}
& \boldmath $\pn{k8.one.gi.dip13.loc}$ & \textbf{\pn{k8.one.gi.dip13.P}}
& \boldmath $\pn{k8.two.pp.dip13.loc}$ & \textbf{\pn{k8.two.pp.dip13.P}}
& \boldmath $\pn{k8.two.gi.dip13.loc}$ & \textbf{\pn{k8.two.gi.dip13.P}} \\
& 0.15
& $\pn{k16.one.pp.dip13.loc}$ & \pn{k16.one.pp.dip13.P}
& $\pn{k16.one.gi.dip13.loc}$ & \pn{k16.one.gi.dip13.P}
& $\pn{k16.two.pp.dip13.loc}$ & \pn{k16.two.pp.dip13.P}
& $\pn{k16.two.gi.dip13.loc}$ & \pn{k16.two.gi.dip13.P} \\
\hline
Peak near $20\,\Msun$
& 0.04
& $\pn{k4.one.pp.peak20.loc}$ & \pn{k4.one.pp.peak20.P}
& $\pn{k4.one.gi.peak20.loc}$ & \pn{k4.one.gi.peak20.P}
& $\pn{k4.two.pp.peak20.loc}$ & \pn{k4.two.pp.peak20.P}
& $\pn{k4.two.gi.peak20.loc}$ & \pn{k4.two.gi.peak20.P} \\
& \textbf{0.07}
& \boldmath $\pn{k8.one.pp.peak20.loc}$ & \textbf{\pn{k8.one.pp.peak20.P}}
& \boldmath $\pn{k8.one.gi.peak20.loc}$ & \textbf{\pn{k8.one.gi.peak20.P}}
& \boldmath $\pn{k8.two.pp.peak20.loc}$ & \textbf{\pn{k8.two.pp.peak20.P}}
& \boldmath $\pn{k8.two.gi.peak20.loc}$ & \textbf{\pn{k8.two.gi.peak20.P}} \\
& 0.15
& $\pn{k16.one.pp.peak20.loc}$ & \pn{k16.one.pp.peak20.P}
& $\pn{k16.one.gi.peak20.loc}$ & \pn{k16.one.gi.peak20.P}
& $\pn{k16.two.pp.peak20.loc}$ & \pn{k16.two.pp.peak20.P}
& $\pn{k16.two.gi.peak20.loc}$ & \pn{k16.two.gi.peak20.P} \\
\hline
Dip near $25\,\Msun$
& 0.04
& $\pn{k4.one.pp.dip25.loc}$ & \pn{k4.one.pp.dip25.P}
& $\pn{k4.one.gi.dip25.loc}$ & \pn{k4.one.gi.dip25.P}
& $\pn{k4.two.pp.dip25.loc}$ & \pn{k4.two.pp.dip25.P}
& $\pn{k4.two.gi.dip25.loc}$ & \pn{k4.two.gi.dip25.P} \\
& \textbf{0.07}
& \boldmath $\pn{k8.one.pp.dip25.loc}$ & \textbf{\pn{k8.one.pp.dip25.P}}
& \boldmath $\pn{k8.one.gi.dip25.loc}$ & \textbf{\pn{k8.one.gi.dip25.P}}
& \boldmath $\pn{k8.two.pp.dip25.loc}$ & \textbf{\pn{k8.two.pp.dip25.P}}
& \boldmath $\pn{k8.two.gi.dip25.loc}$ & \textbf{\pn{k8.two.gi.dip25.P}} \\
& 0.15
& $\pn{k16.one.pp.dip25.loc}$ & \pn{k16.one.pp.dip25.P}
& $\pn{k16.one.gi.dip25.loc}$ & \pn{k16.one.gi.dip25.P}
& $\pn{k16.two.pp.dip25.loc}$ & \pn{k16.two.pp.dip25.P}
& $\pn{k16.two.gi.dip25.loc}$ & \pn{k16.two.gi.dip25.P} \\
\hline
Peak near $30\,\Msun$
& 0.04
& $\pn{k4.one.pp.peak30.loc}$ & \pn{k4.one.pp.peak30.P}
& $\pn{k4.one.gi.peak30.loc}$ & \pn{k4.one.gi.peak30.P}
& $\pn{k4.two.pp.peak30.loc}$ & \pn{k4.two.pp.peak30.P}
& $\pn{k4.two.gi.peak30.loc}$ & \pn{k4.two.gi.peak30.P} \\
& \textbf{0.07}
& \boldmath $\pn{k8.one.pp.peak30.loc}$ & \textbf{\pn{k8.one.pp.peak30.P}}
& \boldmath $\pn{k8.one.gi.peak30.loc}$ & \textbf{\pn{k8.one.gi.peak30.P}}
& \boldmath $\pn{k8.two.pp.peak30.loc}$ & \textbf{\pn{k8.two.pp.peak30.P}}
& \boldmath $\pn{k8.two.gi.peak30.loc}$ & \textbf{\pn{k8.two.gi.peak30.P}} \\
& 0.15
& $\pn{k16.one.pp.peak30.loc}$ & \pn{k16.one.pp.peak30.P}
& $\pn{k16.one.gi.peak30.loc}$ & \pn{k16.one.gi.peak30.P}
& $\pn{k16.two.pp.peak30.loc}$ & \pn{k16.two.pp.peak30.P}
& $\pn{k16.two.gi.peak30.loc}$ & \pn{k16.two.gi.peak30.P} \\
\hline
Peak near $60\,\Msun$
& 0.04
& $\pn{k4.one.pp.peak60.loc}$ & \pn{k4.one.pp.peak60.P}
& $\pn{k4.one.gi.peak60.loc}$ & \pn{k4.one.gi.peak60.P}
& $\pn{k4.two.pp.peak60.loc}$ & \pn{k4.two.pp.peak60.P}
& $\pn{k4.two.gi.peak60.loc}$ & \pn{k4.two.gi.peak60.P} \\
& \textbf{0.07}
& \boldmath $\pn{k8.one.pp.peak60.loc}$ & \textbf{\pn{k8.one.pp.peak60.P}}
& \boldmath $\pn{k8.one.gi.peak60.loc}$ & \textbf{\pn{k8.one.gi.peak60.P}}
& \boldmath $\pn{k8.two.pp.peak60.loc}$ & \textbf{\pn{k8.two.pp.peak60.P}}
& \boldmath $\pn{k8.two.gi.peak60.loc}$ & \textbf{\pn{k8.two.gi.peak60.P}} \\
& 0.15
& $\pn{k16.one.pp.peak60.loc}$ & \pn{k16.one.pp.peak60.P}
& $\pn{k16.one.gi.peak60.loc}$ & \pn{k16.one.gi.peak60.P}
& $\pn{k16.two.pp.peak60.loc}$ & \pn{k16.two.pp.peak60.P}
& $\pn{k16.two.gi.peak60.loc}$ & \pn{k16.two.gi.peak60.P} \\
\hline\hline
\end{tabular}
\caption{Inferred locations and posterior support for peaks and dips in the primary-mass distribution for three choices of $\Delta\ln m_1$ (the width of the interval over which we calculate the derivative).
For each feature, we report the fraction of posterior draws in which we identify a peak or dip ($P$) and, using only these draws, the posterior median and $90\%$ credible interval on its location (in $\Msun$).
The results for our fiducial analysis, $\Delta \ln m_1\approx0.07$, are shown in bold. 
}
\label{tab:derivatives-with-k}
\end{table*}

Small fluctuations in the distribution, particularly in the \PixelPop continuum, may result in multiple sign changes within a given mass interval.
When multiple sign changes are identified, we select the one corresponding to the highest (lowest) value of $\ln p_r(m_1)$ for a peak (dip), where $\ln p_r(m_1)$ is reconstructed by numerically integrating $s(m_1)$ over $\ln m_1$ within each interval.
We also require that the selected peak (dip) is the highest (lowest) value of the reconstructed $\ln p_r(m_1)$ over the entire mass interval.
We use the reconstructed rather than the original $\ln p(m_1)$ to avoid mistaking small-scale fluctuations between \PixelPop bins for the maximum (minimum) within the interval.

Throughout this \emph{Letter}, we report the fraction of posterior draws in which we identify a peak or dip and use only these draws to constrain the location of the corresponding feature.
Across our two mixture models, we find remarkably consistent locations even when the presence of a peak remains uncertain (e.g., the $60\,\Msun$ feature).
The inferred locations are also largely insensitive to the choice of $\Delta\ln m_1$ (see Tab.~\ref{tab:derivatives-with-k}), although the fraction of posterior draws exhibiting each feature generally decreases as broader derivative intervals (larger $\Delta \ln m_1$) can smooth out structure in $p(m_1)$.
When varying $\Delta\ln m_1$ between our analyses, the posterior median locations change by at most $\pn{sum.dK.max}\,\Msun$, with changes of at most $\pn{sum.dK.low.max}\,\Msun$ for the $13\,\Msun$ and $20\,\Msun$ features, highlighting the robustness of our results.

\bibliography{draft}

@PREAMBLE{
 "\providecommand{\noopsort}[1]{}" 
 # "\providecommand{\singleletter}[1]{#1}%" 
}

@article{Rinaldi:2026nyb,
    author = "Rinaldi, Stefano and Wong, Charmaine and Vaccaro, M. Paola and Mislimi, Elvir and Hannuksela, Otto A. and Leong, Samson H. W. and Mapelli, Michela",
    title = "{When black holes align: A subpopulation of aligned massive binary black holes observed via gravitational waves}",
    eprint = "2606.23305",
    archivePrefix = "arXiv",
    primaryClass = "astro-ph.HE",
    doi = "10.1051/0004-6361/202661600",
    journal = "Astron. Astrophys.",
    volume = "714",
    pages = "L4",
    year = "2026"
}

@article{Berry:2026qni,
    author = "Berry, Christopher P. L. and Williams, Daniel",
    title = "{A catalogue of insights from the fourth LIGO-Virgo-KAGRA observing run}",
    eprint = "2609.03859",
    archivePrefix = "arXiv",
    primaryClass = "astro-ph.HE",
    reportNumber = "DCC-P2600462",
    doi = "10.1038/s41550-026-03011-4",
    journal = "Nature Astron.",
    volume = "10",
    number = "11",
    pages = "1608--1613",
    year = "2026"
}

@article{Zeeshan:2026mpr,
    author = "Zeeshan, Muhammad and O'Shaughnessy, Richard",
    title = "{Uncovering Hierarchical Sub-Population of Binary Black Holes}",
    eprint = "2607.15431",
    archivePrefix = "arXiv",
    primaryClass = "astro-ph.HE",
    month = "7",
    journal = {arXiv eprints},
    year = "2026"
}

@article{OShaughnessy:2026xrd,
    author = "O'Shaughnessy, R. and Zeeshan, M. and Qazalbash, M.",
    title = "{Physics-based phenomenological modeling of binary black hole hierarchical formation 2: Autodifferentiable functional inference of hierarchical compact-binary populations}",
    eprint = "2609.06728",
    archivePrefix = "arXiv",
    primaryClass = "gr-qc",
    reportNumber = "LIGO-P2600421",
    month = "9",
    journal = {arXiv eprints},
    year = "2026"
}

@article{Ginat:2026awh,
    author = "Ginat, Yonadav Barry and Antonini, Fabio and Flanagan, Elizabeth and Gieles, Mark",
    title = "{Second-Generation Mass Peak in the Gravitational-Wave Population as a Probe of Globular Clusters}",
    eprint = "2604.07456",
    archivePrefix = "arXiv",
    primaryClass = "astro-ph.HE",
    month = "4",
    journal = {arXiv eprints},
    year = "2026"
}

@article{Tagawa:2020dxe,
    author = "Tagawa, Hiromichi and Haiman, Zoltan and Bartos, Imre and Kocsis, Bence",
    title = "{Spin Evolution of Stellar-mass Black Hole Binaries in Active Galactic Nuclei}",
    eprint = "2004.11914",
    archivePrefix = "arXiv",
    primaryClass = "astro-ph.HE",
    doi = "10.3847/1538-4357/aba2cc",
    journal = "Astrophys. J.",
    volume = "899",
    number = "1",
    pages = "26",
    year = "2020"
}

@article{vanSon:2020zbk,
    author = "van Son, L. A. C. and de Mink, S. E. and Broekgaarden, F. S. and Renzo, M. and Justham, S. and Laplace, E. and Moran-Fraile, J. and Hendriks, D. D. and Farmer, R.",
    title = "{Polluting the pair-instability mass gap for binary black holes through super-Eddington accretion in isolated binaries}",
    eprint = "2004.05187",
    archivePrefix = "arXiv",
    primaryClass = "astro-ph.HE",
    doi = "10.3847/1538-4357/ab9809",
    journal = "Astrophys. J.",
    volume = "897",
    number = "1",
    pages = "100",
    year = "2020"
}

@article{Mapelli:2021gyv,
    author = "Mapelli, Michela and Bouffanais, Yann and Santoliquido, Filippo and Sedda, Manuel Arca and Artale, M. Celeste",
    title = "{The cosmic evolution of binary black holes in young, globular, and nuclear star clusters: rates, masses, spins, and mixing fractions}",
    eprint = "2109.06222",
    archivePrefix = "arXiv",
    primaryClass = "astro-ph.HE",
    doi = "10.1093/mnras/stac422",
    journal = "Mon. Not. Roy. Astron. Soc.",
    volume = "511",
    number = "4",
    pages = "5797--5816",
    year = "2022"
}

@article{Rodriguez:2018pss,
    author = "Rodriguez, Carl L. and Amaro-Seoane, Pau and Chatterjee, Sourav and Kremer, Kyle and Rasio, Frederic A. and Samsing, Johan and Ye, Claire S. and Zevin, Michael",
    title = "{Post-Newtonian Dynamics in Dense Star Clusters: Formation, Masses, and Merger Rates of Highly-Eccentric Black Hole Binaries}",
    eprint = "1811.04926",
    archivePrefix = "arXiv",
    primaryClass = "astro-ph.HE",
    doi = "10.1103/PhysRevD.98.123005",
    journal = "Phys. Rev. D",
    volume = "98",
    number = "12",
    pages = "123005",
    year = "2018"
}

@article{Sharpe:2024jpr,
    author = "Sharpe, K. and van Son, L. A. C. and de Mink, S. E. and Farmer, R. and Marchant, P. and Koenigsberger, G.",
    title = "{Investigating the Chemically Homogeneous Evolution Channel and Its Role in the Formation of the Enigmatic Binary Black Hole Progenitor Candidate HD 5980}",
    eprint = "2402.12438",
    archivePrefix = "arXiv",
    primaryClass = "astro-ph.SR",
    doi = "10.3847/1538-4357/ad2f3e",
    journal = "Astrophys. J.",
    volume = "966",
    number = "1",
    pages = "9",
    year = "2024"
}

@ARTICLE{2020A&A...641A..86H,
       author = {{Hastings}, B. and {Langer}, N. and {Koenigsberger}, G.},
        title = "{Internal circulation in tidally locked massive binary stars: Consequences for double black hole formation}",
      journal = {\aap},
         year = 2020,
        month = sep,
       volume = {641},
          eid = {A86},
        pages = {A86},
          doi = {10.1051/0004-6361/202038499},
archivePrefix = {arXiv},
       eprint = {2007.11299},
 primaryClass = {astro-ph.SR},
       adsurl = {https://scixplorer.org/abs/2020A&A...641A..86H}
}

@unpublished{Vitale-Salvatore:inprep,
  author = "Vitale, Salvatore",
  year = "in prep",
  journal = {in preparation},
  title = "In preparation",
  note = "In preparation."
}

@article{Olejak:2022zee,
    author = "Olejak, Aleksandra and Fryer, Chris L. and Belczynski, Krzysztof and Baibhav, Vishal",
    title = "{The role of supernova convection for the lower mass gap in the isolated binary formation of gravitational wave sources}",
    eprint = "2204.09061",
    archivePrefix = "arXiv",
    primaryClass = "astro-ph.HE",
    doi = "10.1093/mnras/stac2359",
    journal = "Mon. Not. Roy. Astron. Soc.",
    volume = "516",
    number = "2",
    pages = "2252--2271",
    year = "2022"
}

@article{Spera:2017fyx,
    author = "Spera, Mario and Mapelli, Michela",
    title = "{Very massive stars, pair-instability supernovae and intermediate-mass black holes with the SEVN code}",
    eprint = "1706.06109",
    archivePrefix = "arXiv",
    primaryClass = "astro-ph.SR",
    doi = "10.1093/mnras/stx1576",
    journal = "Mon. Not. Roy. Astron. Soc.",
    volume = "470",
    number = "4",
    pages = "4739--4749",
    year = "2017"
}

@article{Woosley:2016hmi,
    author = "Woosley, S. E.",
    title = "{Pulsational Pair-Instability Supernovae}",
    eprint = "1608.08939",
    archivePrefix = "arXiv",
    primaryClass = "astro-ph.HE",
    doi = "10.3847/1538-4357/836/2/244",
    journal = "Astrophys. J.",
    volume = "836",
    number = "2",
    pages = "244",
    year = "2017"
}

@article{Hussain:2026mxk,
    author = "Hussain, Asad and Isi, Maximiliano and Zimmerman, Aaron",
    title = "{Three subpopulations of binary black holes in mass, spin magnitudes and tilts following GWTC-5}",
    eprint = "2610.32935",
    archivePrefix = "arXiv",
    primaryClass = "astro-ph.HE",
    reportNumber = "LIGO-P2600556, UT-WI-27-2026",
    month = "10",
    year = "2026",
    journal = {arXiv eprints}
}

@article{Flanagan:2026btu,
    author = "Flanagan, Elizabeth and Stegmann, Jakob and Romero-Shaw, Isobel and Callister, Thomas and Olejak, Aleksandra and Antonini, Fabio",
    title = "{Distinct spin properties and astrophysical origin of low mass binary black holes in gravitational wave data}",
    eprint = "2607.00565",
    archivePrefix = "arXiv",
    primaryClass = "astro-ph.HE",
    month = "7",
    year = "2026",
    journal = {arXiv eprints}
}

@article{Galaudage:2024meo,
    author = "Galaudage, Shanika and Lamberts, Astrid",
    title = "{Compactness peaks: An astrophysical interpretation of the mass distribution of merging binary black holes}",
    eprint = "2407.17561",
    archivePrefix = "arXiv",
    primaryClass = "astro-ph.HE",
    doi = "10.1051/0004-6361/202451654",
    journal = "Astron. Astrophys.",
    volume = "694",
    pages = "A186",
    year = "2025"
}

@article{Schneider:2023mxe,
    author = "Schneider, Fabian R. N. and Podsiadlowski, Philipp and Laplace, Eva",
    title = "{Bimodal Black Hole Mass Distribution and Chirp Masses of Binary Black Hole Mergers}",
    eprint = "2305.02380",
    archivePrefix = "arXiv",
    primaryClass = "astro-ph.HE",
    doi = "10.3847/2041-8213/acd77a",
    journal = "Astrophys. J. Lett.",
    volume = "950",
    number = "2",
    pages = "L9",
    year = "2023"
}

@article{Li:2024jzi,
    author = "Li, Yin-Jie and Tang, Shao-Peng and Gao, Shi-Jie and Wu, Dao-Cheng and Wang, Yuan-Zhu",
    title = "{Exploring Field-evolution and Dynamical-capture Coalescing Binary Black Holes in GWTC-3}",
    eprint = "2404.09668",
    archivePrefix = "arXiv",
    primaryClass = "astro-ph.HE",
    doi = "10.3847/1538-4357/ad83b5",
    journal = "Astrophys. J.",
    volume = "977",
    number = "1",
    pages = "67",
    year = "2024"
}

@article{Corelli:2026thw,
    author = "Corelli, Alessia and Gerosa, Davide and Mould, Matthew and Fabbri, Cecilia Maria",
    title = "{Variance of gravitational-wave populations}",
    eprint = "2603.00239",
    archivePrefix = "arXiv",
    primaryClass = "astro-ph.HE",
    month = "2",
    year = "2026",
    journal = {arXiv eprints}
}

@article{Antonini:2022vib,
    author = "Antonini, Fabio and Gieles, Mark and Dosopoulou, Fani and Chattopadhyay, Debatri",
    title = "{Coalescing black hole binaries from globular clusters: mass distributions and comparison to gravitational wave data from GWTC-3}",
    eprint = "2208.01081",
    archivePrefix = "arXiv",
    primaryClass = "astro-ph.HE",
    doi = "10.1093/mnras/stad972",
    journal = "Mon. Not. Roy. Astron. Soc.",
    volume = "522",
    number = "1",
    pages = "466--476",
    year = "2023"
}

@article{Tong:2025wpz,
    author = "Tong, Hui and others",
    title = "{Evidence of the pair-instability gap from black-hole masses}",
    eprint = "2509.04151",
    archivePrefix = "arXiv",
    primaryClass = "astro-ph.HE",
    doi = "10.1038/s41586-026-10359-0",
    journal = "Nature",
    volume = "652",
    number = "8111",
    pages = "874--877",
    year = "2026"
}

@article{Disberg:2023gel,
    author = "Disberg, Paul and Nelemans, Gijs",
    title = "{Failed supernovae as a natural explanation for the binary black hole mass distribution}",
    eprint = "2306.14332",
    archivePrefix = "arXiv",
    primaryClass = "astro-ph.HE",
    doi = "10.1051/0004-6361/202245693",
    journal = "Astron. Astrophys.",
    volume = "676",
    pages = "A31",
    year = "2023"
}

@article{Legred:2026oiz,
    author = "Legred, Isaac and Golomb, Jacob and Chatziioannou, Katerina",
    title = "{Low-mass failed supernovae and the 10M{\ensuremath{\odot}} peak in the merging black hole mass distribution}",
    eprint = "2604.01420",
    archivePrefix = "arXiv",
    primaryClass = "astro-ph.HE",
    doi = "10.1103/mnzq-w1b5",
    journal = "Phys. Rev. D",
    volume = "114",
    number = "10",
    pages = "103023",
    year = "2026"
}

@article{Torniamenti:2025abq,
    author = "Torniamenti, Stefano and Mapelli, Michela and Boco, Lumen and Simonato, Filippo and Iorio, Giuliano and Korb, Erika",
    title = "{Optically thick winds of very massive stars suppress intermediate-mass black hole formation}",
    eprint = "2510.12465",
    archivePrefix = "arXiv",
    primaryClass = "astro-ph.HE",
    doi = "10.1051/0004-6361/202557817",
    journal = "Astron. Astrophys.",
    volume = "707",
    pages = "A38",
    year = "2026"
}

@article{Vink:2011is,
    author = "Vink, Jorick S.",
    title = "{The theory of stellar winds}",
    eprint = "1112.0952",
    archivePrefix = "arXiv",
    primaryClass = "astro-ph.SR",
    doi = "10.1007/s10509-011-0636-7",
    journal = "Astrophys. Space Sci.",
    volume = "336",
    pages = "163",
    year = "2011"
}

@article{Merritt:2025spl,
    author = "Merritt, JD. and Stevenson, Simon and Sander, Andreas and Mandel, Ilya and Riley, Jeff and Farr, Ben and van Son, L. A. C. and Wagg, Tom and Vinciguerra, Serena and Jose, Holden",
    title = "{Implications of Modern Mass-loss Rates for Massive Stars}",
    eprint = "2507.17052",
    archivePrefix = "arXiv",
    primaryClass = "astro-ph.SR",
    doi = "10.3847/1538-4357/ae75fd",
    journal = "Astrophys. J.",
    volume = "1005",
    number = "1",
    pages = "79",
    year = "2026"
}

@ARTICLE{2026arXiv260726147R,
       author = {{Romagnolo}, Amedeo and {Broekgaarden}, Floor S. and {Gormaz-Matamala}, Alex C. and {de S{\'a}}, Lucas M. and {Pauli}, Daniel and {Gilkis}, Avishai and {Boco}, Lumen and {Mapelli}, Michela and {Antoniadis}, Konstantinos and {Binu}, Laya},
        title = "{The Stellar Winds Atlas II: Black Hole Formation at Solar Metallicity}",
      journal = {arXiv e-prints},
         year = 2026,
        month = jul,
          eid = {arXiv:2607.26147},
        pages = {arXiv:2607.26147},
          doi = {10.48550/arXiv.2607.26147},
archivePrefix = {arXiv},
       eprint = {2607.26147},
 primaryClass = {astro-ph.SR},
       adsurl = {https://ui.adsabs.harvard.edu/abs/2026arXiv260726147R}
}

@article{Zevin:2020gbd,
    author = "Zevin, Michael and Bavera, Simone S. and Berry, Christopher P. L. and Kalogera, Vicky and Fragos, Tassos and Marchant, Pablo and Rodriguez, Carl L. and Antonini, Fabio and Holz, Daniel E. and Pankow, Chris",
    title = "{One Channel to Rule Them All? Constraining the Origins of Binary Black Holes Using Multiple Formation Pathways}",
    eprint = "2011.10057",
    archivePrefix = "arXiv",
    primaryClass = "astro-ph.HE",
    doi = "10.3847/1538-4357/abe40e",
    journal = "Astrophys. J.",
    volume = "910",
    number = "2",
    pages = "152",
    year = "2021"
}

@article{Mandel:2016prl,
    author = "Mandel, Ilya and Farr, Will M. and Colonna, Andrea and Stevenson, Simon and Ti\v{n}o, Peter and Veitch, John",
    title = "{Model-independent inference on compact-binary observations}",
    eprint = "1608.08223",
    primaryClass = "astro-ph.HE",
    doi = "10.1093/mnras/stw2883",
    journal = "Mon. Not. Roy. Astron. Soc.",
    volume = "465",
    number = "3",
    pages = "3254--3260",
    year = "2017"
}

@article{Heinzel:2024hva,
  title={Nonparametric analysis of correlations in the binary black hole population with LIGO-Virgo-KAGRA data},
  author={Heinzel, Jack and Mould, Matthew and Vitale, Salvatore},
  journal={arXiv preprint arXiv:2406.16844},
  year={2024}
}

@misc{Ray:2024hos,
    author = "Ray, Anarya and Maga\~na Hernandez, Ignacio and Breivik, Katelyn and Creighton, Jolien",
    title = "{Searching for binary black hole sub-populations in gravitational wave data using binned Gaussian processes}",
    eprint = "2404.03166",
    archivePrefix = "arXiv",
    primaryClass = "astro-ph.HE",
    reportNumber = "LIGO-P2400115",
    month = "4",
    year = "2024"
}

@article{Ng:2020qpk,
    author = "Ng, Ken K. Y. and Vitale, Salvatore and Farr, Will M. and Rodriguez, Carl L.",
    title = "{Probing multiple populations of compact binaries with third-generation gravitational-wave detectors}",
    eprint = "2012.09876",
    archivePrefix = "arXiv",
    primaryClass = "astro-ph.CO",
    reportNumber = "LIGO-P2000540",
    doi = "10.3847/2041-8213/abf8be",
    journal = "Astrophys. J. Lett.",
    volume = "913",
    number = "1",
    pages = "L5",
    year = "2021"
}

@article{Mould:2022xeu,
    author = "Mould, Matthew and Gerosa, Davide and Broekgaarden, Floor S. and Steinle, Nathan",
    title = "{Which black hole formed first? Mass-ratio reversal in massive binary stars from gravitational-wave data}",
    eprint = "2205.12329",
    archivePrefix = "arXiv",
    primaryClass = "astro-ph.HE",
    doi = "10.1093/mnras/stac2859",
    journal = "Mon. Not. Roy. Astron. Soc.",
    volume = "517",
    number = "2",
    pages = "2738--2745",
    year = "2022"
}

@article{Talbot:2018cva,
    author = "Talbot, Colm and Thrane, Eric",
    title = "{Measuring the binary black hole mass spectrum with an astrophysically motivated parameterization}",
    eprint = "1801.02699",
    archivePrefix = "arXiv",
    primaryClass = "astro-ph.HE",
    doi = "10.3847/1538-4357/aab34c",
    journal = "Astrophys. J.",
    volume = "856",
    number = "2",
    pages = "173",
    year = "2018"
}

@article{Adamcewicz:2022hce,
    author = "Adamcewicz, Christian and Thrane, Eric",
    title = "{Do unequal-mass binary black hole systems have larger \ensuremath{\chi}eff? Probing correlations with copulas in gravitational-wave astronomy}",
    eprint = "2208.03405",
    archivePrefix = "arXiv",
    primaryClass = "astro-ph.HE",
    doi = "10.1093/mnras/stac2961",
    journal = "Mon. Not. Roy. Astron. Soc.",
    volume = "517",
    number = "3",
    pages = "3928--3937",
    year = "2022"
}

@article{Adamcewicz:2023mov,
    author = "Adamcewicz, Christian and Lasky, Paul D. and Thrane, Eric",
    title = "{Evidence for a Correlation between Binary Black Hole Mass Ratio and Black Hole Spins}",
    eprint = "2307.15278",
    archivePrefix = "arXiv",
    primaryClass = "astro-ph.HE",
    doi = "10.3847/1538-4357/acf763",
    journal = "Astrophys. J.",
    volume = "958",
    number = "1",
    pages = "13",
    year = "2023"
}

@article{Sadiq:2021fin,
    author = "Sadiq, Jam and Dent, Thomas and Wysocki, Daniel",
    title = "{Flexible and fast estimation of binary merger population distributions with an adaptive kernel density estimator}",
    eprint = "2112.12659",
    archivePrefix = "arXiv",
    primaryClass = "gr-qc",
    doi = "10.1103/PhysRevD.105.123014",
    journal = "Phys. Rev. D",
    volume = "105",
    number = "12",
    pages = "123014",
    year = "2022"
}

@article{Fishbach:2018edt,
    author = "Fishbach, Maya and Holz, Daniel E. and Farr, Will M.",
    title = "{Does the Black Hole Merger Rate Evolve with Redshift?}",
    eprint = "1805.10270",
    archivePrefix = "arXiv",
    primaryClass = "astro-ph.HE",
    doi = "10.3847/2041-8213/aad800",
    journal = "Astrophys. J. Lett.",
    volume = "863",
    number = "2",
    pages = "L41",
    year = "2018"
}

@article{Rinaldi:2021bhm,
    author = "Rinaldi, Stefano and Del Pozzo, Walter",
    title = "{(H)DPGMM: a hierarchy of Dirichlet process Gaussian mixture models for the inference of the black hole mass function}",
    eprint = "2109.05960",
    archivePrefix = "arXiv",
    primaryClass = "astro-ph.IM",
    doi = "10.1093/mnras/stab3224",
    journal = "Mon. Not. Roy. Astron. Soc.",
    volume = "509",
    number = "4",
    pages = "5454--5466",
    year = "2021"
}

@article{Romero-Shaw:2022ctb,
    author = "Romero-Shaw, Isobel M. and Thrane, Eric and Lasky, Paul D.",
    title = "{When models fail: An introduction to posterior predictive checks and model misspecification in gravitational-wave astronomy}",
    eprint = "2202.05479",
    archivePrefix = "arXiv",
    primaryClass = "astro-ph.IM",
    doi = "10.1017/pasa.2022.24",
    journal = "Publ. Astron. Soc. Austral.",
    volume = "39",
    pages = "e025",
    year = "2022"
}

@misc{Essick:2023upv,
    author = "Essick, Reed and Fishbach, Maya",
    title = "{DAGnabbit! Ensuring Consistency between Noise and Detection in Hierarchical Bayesian Inference}",
    eprint = "2310.02017",
    archivePrefix = "arXiv",
    primaryClass = "gr-qc",
    month = "10",
    year = "2023"
}

@article{KAGRA:2021duu,
    author = "Abbott, R. and others",
    collaboration = "KAGRA, VIRGO, LIGO Scientific",
    title = "{Population of Merging Compact Binaries Inferred Using Gravitational Waves through GWTC-3}",
    eprint = "2111.03634",
    archivePrefix = "arXiv",
    primaryClass = "astro-ph.HE",
    reportNumber = "LIGO-P2100239 ; Data release: https://zenodo.org/record/5655785, LIGO-P2100239",
    doi = "10.1103/PhysRevX.13.011048",
    journal = "Phys. Rev. X",
    volume = "13",
    number = "1",
    pages = "011048",
    year = "2023"
}

@article{Callister:2021fpo,
    author = "Callister, Thomas A. and Haster, Carl-Johan and Ng, Ken K. Y. and Vitale, Salvatore and Farr, Will M.",
    title = "{Who Ordered That? Unequal-mass Binary Black Hole Mergers Have Larger Effective Spins}",
    eprint = "2106.00521",
    archivePrefix = "arXiv",
    primaryClass = "astro-ph.HE",
    doi = "10.3847/2041-8213/ac2ccc",
    journal = "Astrophys. J. Lett.",
    volume = "922",
    number = "1",
    pages = "L5",
    year = "2021"
}

@article{TheLIGOScientific:2014jea,
      author         = "Aasi, J. and others",
      title          = "{Advanced LIGO}",
      collaboration  = "LIGO Scientific",
      journal        = "Class. Quant. Grav.",
      volume         = "32",
      year           = "2015",
      pages          = "074001",
      doi            = "10.1088/0264-9381/32/7/074001",
      eprint         = "1411.4547",
      archivePrefix  = "arXiv",
      primaryClass   = "gr-qc",
      SLACcitation   = "%%CITATION = ARXIV:1411.4547;%%"
}

@article{TheVirgo:2014hva,
      author         = "Acernese, F. and others",
      title          = "{Advanced Virgo: a second-generation interferometric
                        gravitational wave detector}",
      collaboration  = "VIRGO",
      journal        = "Class. Quant. Grav.",
      volume         = "32",
      year           = "2015",
      number         = "2",
      pages          = "024001",
      doi            = "10.1088/0264-9381/32/2/024001",
      eprint         = "1408.3978",
      archivePrefix  = "arXiv",
      primaryClass   = "gr-qc",
      SLACcitation   = "%%CITATION = ARXIV:1408.3978;%%"
}

@article{Bavera:2020uch,
    author = "Bavera, Simone S. and others",
    title = "{The impact of mass-transfer physics on the observable properties of field binary black hole populations}",
    eprint = "2010.16333",
    archivePrefix = "arXiv",
    primaryClass = "astro-ph.HE",
    doi = "10.1051/0004-6361/202039804",
    journal = "Astron. Astrophys.",
    volume = "647",
    pages = "A153",
    year = "2021"
}

@article{Broekgaarden:2022nst,
    author = "Broekgaarden, Floor S. and Stevenson, Simon and Thrane, Eric",
    title = "{Signatures of Mass Ratio Reversal in Gravitational Waves from Merging Binary Black Holes}",
    eprint = "2205.01693",
    archivePrefix = "arXiv",
    primaryClass = "astro-ph.HE",
    doi = "10.3847/1538-4357/ac8879",
    journal = "Astrophys. J.",
    volume = "938",
    number = "1",
    pages = "45",
    year = "2022"
}

@article{Pratten:2020ceb,
    author = "Pratten, Geraint and others",
    title = "{Computationally efficient models for the dominant and subdominant harmonic modes of precessing binary black holes}",
    eprint = "2004.06503",
    archivePrefix = "arXiv",
    primaryClass = "gr-qc",
    doi = "10.1103/PhysRevD.103.104056",
    journal = "Phys. Rev. D",
    volume = "103",
    number = "10",
    pages = "104056",
    year = "2021"
}

@article{Thrane:2018qnx,
    author = "Thrane, Eric and Talbot, Colm",
    title = "{An introduction to Bayesian inference in gravitational-wave astronomy: parameter estimation, model selection, and hierarchical models}",
    eprint = "1809.02293",
    archivePrefix = "arXiv",
    primaryClass = "astro-ph.IM",
    doi = "10.1017/pasa.2019.2",
    journal = "Publ. Astron. Soc. Austral.",
    volume = "36",
    pages = "e010",
    year = "2019"
}

@article{Mandel:2018mve,
    author = "Mandel, Ilya and Farr, Will M. and Gair, Jonathan R.",
    title = "{Extracting distribution parameters from multiple uncertain observations with selection biases}",
    eprint = "1809.02063",
    archivePrefix = "arXiv",
    primaryClass = "physics.data-an",
    doi = "10.1093/mnras/stz896",
    journal = "Mon. Not. Roy. Astron. Soc.",
    volume = "486",
    number = "1",
    pages = "1086--1093",
    year = "2019"
}

@article{Mapelli:2019bnp,
    author = "Mapelli, Michela and Giacobbo, Nicola and Santoliquido, Filippo and Artale, M. Celeste",
    title = "{The properties of merging black holes and neutron stars across cosmic time}",
    eprint = "1902.01419",
    archivePrefix = "arXiv",
    primaryClass = "astro-ph.HE",
    doi = "10.1093/mnras/stz1150",
    journal = "Mon. Not. Roy. Astron. Soc.",
    volume = "487",
    number = "1",
    pages = "2--13",
    year = "2019"
}

@article{Gerosa:2017kvu,
    author = "Gerosa, Davide and Berti, Emanuele",
    title = "{Are merging black holes born from stellar collapse or previous mergers?}",
    eprint = "1703.06223",
    archivePrefix = "arXiv",
    primaryClass = "gr-qc",
    doi = "10.1103/PhysRevD.95.124046",
    journal = "Phys. Rev. D",
    volume = "95",
    number = "12",
    pages = "124046",
    year = "2017"
}

@article{Edelman:2021zkw,
    author = "Edelman, Bruce and Doctor, Zoheyr and Godfrey, Jaxen and Farr, Ben",
    title = "{Ain\textquoteright{}t No Mountain High Enough: Semiparametric Modeling of LIGO\textendash{}Virgo\textquoteright{}s Binary Black Hole Mass Distribution}",
    eprint = "2109.06137",
    archivePrefix = "arXiv",
    primaryClass = "astro-ph.HE",
    reportNumber = "LIGO-P2100300",
    doi = "10.3847/1538-4357/ac3667",
    journal = "Astrophys. J.",
    volume = "924",
    number = "2",
    pages = "101",
    year = "2022"
}

@article{Edelman:2022ydv,
    author = "Edelman, Bruce and Farr, Ben and Doctor, Zoheyr",
    title = "{Cover Your Basis: Comprehensive Data-driven Characterization of the Binary Black Hole Population}",
    eprint = "2210.12834",
    archivePrefix = "arXiv",
    primaryClass = "astro-ph.HE",
    reportNumber = "LIGO-P2200312",
    doi = "10.3847/1538-4357/acb5ed",
    journal = "Astrophys. J.",
    volume = "946",
    number = "1",
    pages = "16",
    year = "2023"
}

@article{Tiwari:2021yvr,
    author = "Tiwari, Vaibhav",
    title = "{Exploring Features in the Binary Black Hole Population}",
    eprint = "2111.13991",
    archivePrefix = "arXiv",
    primaryClass = "astro-ph.HE",
    doi = "10.3847/1538-4357/ac589a",
    journal = "Astrophys. J.",
    volume = "928",
    number = "2",
    pages = "155",
    year = "2022"
}

@article{Tiwari:2020otp,
    author = "Tiwari, Vaibhav and Fairhurst, Stephen",
    title = "{The Emergence of Structure in the Binary Black Hole Mass Distribution}",
    eprint = "2011.04502",
    archivePrefix = "arXiv",
    primaryClass = "astro-ph.HE",
    doi = "10.3847/2041-8213/abfbe7",
    journal = "Astrophys. J. Lett.",
    volume = "913",
    number = "2",
    pages = "L19",
    year = "2021"
}

@article{Tiwari:2020vym,
    author = "Tiwari, Vaibhav",
    title = "{VAMANA: modeling binary black hole population with minimal assumptions}",
    eprint = "2006.15047",
    archivePrefix = "arXiv",
    primaryClass = "astro-ph.HE",
    doi = "10.1088/1361-6382/ac0b54",
    journal = "Class. Quant. Grav.",
    volume = "38",
    number = "15",
    pages = "155007",
    year = "2021"
}

@article{Gerosa:2021mno,
    author = "Gerosa, Davide and Fishbach, Maya",
    title = "{Hierarchical mergers of stellar-mass black holes and their gravitational-wave signatures}",
    eprint = "2105.03439",
    archivePrefix = "arXiv",
    primaryClass = "astro-ph.HE",
    doi = "10.1038/s41550-021-01398-w",
    journal = "Nature Astron.",
    volume = "5",
    number = "8",
    pages = "8",
    year = "2021"
}

@article{Mckernan:2017ssq,
    author = "Mckernan, B. and others",
    title = "{Constraining Stellar-mass Black Hole Mergers in AGN Disks Detectable with LIGO}",
    eprint = "1702.07818",
    archivePrefix = "arXiv",
    primaryClass = "astro-ph.HE",
    doi = "10.3847/1538-4357/aadae5",
    journal = "Astrophys. J.",
    volume = "866",
    number = "1",
    pages = "66",
    year = "2018"
}

@article{McKernan:2019beu,
    author = "McKernan, B. and Ford, K. E. S. and O'Shaughnessy, R. and Wysocki, D.",
    title = "{Monte Carlo simulations of black hole mergers in AGN discs: Low $\chi_{\rm eff}$ mergers and predictions for LIGO}",
    eprint = "1907.04356",
    archivePrefix = "arXiv",
    primaryClass = "astro-ph.HE",
    doi = "10.1093/mnras/staa740",
    journal = "Mon. Not. Roy. Astron. Soc.",
    volume = "494",
    number = "1",
    pages = "1203--1216",
    year = "2020"
}

@article{Stone:2016wzz,
    author = "Stone, Nicholas C. and Metzger, Brian D. and Haiman, Zolt\'an",
    title = "{Assisted inspirals of stellar mass black holes embedded in AGN discs: solving the \textquoteleft{}final au problem\textquoteright{}}",
    eprint = "1602.04226",
    archivePrefix = "arXiv",
    primaryClass = "astro-ph.GA",
    doi = "10.1093/mnras/stw2260",
    journal = "Mon. Not. Roy. Astron. Soc.",
    volume = "464",
    number = "1",
    pages = "946--954",
    year = "2017"
}

@article{Tagawa:2021ofj,
    author = "Tagawa, Hiromichi and Haiman, Zolt\'an and Bartos, Imre and Kocsis, Bence and Omukai, Kazuyuki",
    title = "{Signatures of hierarchical mergers in black hole spin and mass distribution}",
    eprint = "2104.09510",
    archivePrefix = "arXiv",
    primaryClass = "astro-ph.HE",
    doi = "10.1093/mnras/stab2315",
    journal = "Mon. Not. Roy. Astron. Soc.",
    volume = "507",
    number = "3",
    pages = "3362--3380",
    year = "2021"
}

@article{Tagawa:2019osr,
    author = "Tagawa, Hiromichi and Haiman, Zoltan and Kocsis, Bence",
    title = "{Formation and Evolution of Compact Object Binaries in AGN Disks}",
    eprint = "1912.08218",
    archivePrefix = "arXiv",
    primaryClass = "astro-ph.GA",
    doi = "10.3847/1538-4357/ab9b8c",
    journal = "Astrophys. J.",
    volume = "898",
    number = "1",
    pages = "25",
    year = "2020"
}

@article{Yang:2020lhq,
    author = "Yang, Y. and Bartos, I. and Haiman, Z. and Kocsis, B. and M\'arka, S. and Tagawa, H.",
    title = "{Cosmic Evolution of Stellar-mass Black Hole Merger Rate in Active Galactic Nuclei}",
    eprint = "2003.08564",
    archivePrefix = "arXiv",
    primaryClass = "astro-ph.HE",
    doi = "10.3847/1538-4357/ab91b4",
    journal = "Astrophys. J.",
    volume = "896",
    number = "2",
    pages = "138",
    year = "2020"
}

@article{Bartos_2017,
  title={Rapid and bright stellar-mass binary black hole mergers in active galactic nuclei},
  author={Bartos, Imre and Kocsis, Bence and Haiman, Zolt{\'a}n and M{\'a}rka, Szabolcs},
  journal={The Astrophysical Journal},
  volume={835},
  number={2},
  pages={165},
  year={2017},
  publisher={IOP Publishing}
}

@article{Belczynski:2017gds,
    author = "Belczynski, K. and others",
    title = "{Evolutionary roads leading to low effective spins, high black hole masses, and O1/O2 rates for LIGO/Virgo binary black holes}",
    eprint = "1706.07053",
    archivePrefix = "arXiv",
    primaryClass = "astro-ph.HE",
    doi = "10.1051/0004-6361/201936528",
    journal = "Astron. Astrophys.",
    volume = "636",
    pages = "A104",
    year = "2020"
}

@article{Mandel:2015qlu,
    author = "Mandel, Ilya and de Mink, Selma E.",
    title = "{Merging binary black holes formed through chemically homogeneous evolution in short-period stellar binaries}",
    eprint = "1601.00007",
    archivePrefix = "arXiv",
    primaryClass = "astro-ph.HE",
    doi = "10.1093/mnras/stw379",
    journal = "Mon. Not. Roy. Astron. Soc.",
    volume = "458",
    number = "3",
    pages = "2634--2647",
    year = "2016"
}

@article{Marchant:2016wow,
    author = "Marchant, Pablo and Langer, Norbert and Podsiadlowski, Philipp and Tauris, Thomas M. and Moriya, Takashi J.",
    title = "{A new route towards merging massive black holes}",
    eprint = "1601.03718",
    archivePrefix = "arXiv",
    primaryClass = "astro-ph.SR",
    doi = "10.1051/0004-6361/201628133",
    journal = "Astron. Astrophys.",
    volume = "588",
    pages = "A50",
    year = "2016"
}

@article{Farah:2023vsc,
    author = "Farah, Amanda M. and Edelman, Bruce and Zevin, Michael and Fishbach, Maya and Ezquiaga, Jose Mar\'\i{}a and Farr, Ben and Holz, Daniel E.",
    title = "{Things That Might Go Bump in the Night: Assessing Structure in the Binary Black Hole Mass Spectrum}",
    eprint = "2301.00834",
    archivePrefix = "arXiv",
    primaryClass = "astro-ph.HE",
    doi = "10.3847/1538-4357/aced02",
    journal = "Astrophys. J.",
    volume = "955",
    number = "2",
    pages = "107",
    year = "2023"
}

@article{Cheng:2023ddt,
    author = "Cheng, April Qiu and Zevin, Michael and Vitale, Salvatore",
    title = "{What You Don\textquoteright{}t Know Can Hurt You: Use and Abuse of Astrophysical Models in Gravitational-wave Population Analyses}",
    eprint = "2307.03129",
    archivePrefix = "arXiv",
    primaryClass = "astro-ph.HE",
    reportNumber = "LIGO DCC: P2300200",
    doi = "10.3847/1538-4357/aced98",
    journal = "Astrophys. J.",
    volume = "955",
    number = "2",
    pages = "127",
    year = "2023"
}

@misc{Essick:2022ojx,
    author = "Essick, Reed and Farr, Will",
    title = "{Precision Requirements for Monte Carlo Sums within Hierarchical Bayesian Inference}",
    eprint = "2204.00461",
    archivePrefix = "arXiv",
    primaryClass = "astro-ph.IM",
    month = "4",
    year = "2022"
}

@article{KAGRA:2020tym,
    author = "Akutsu, T. and others",
    collaboration = "KAGRA",
    title = "{Overview of KAGRA: Detector design and construction history}",
    eprint = "2005.05574",
    archivePrefix = "arXiv",
    primaryClass = "physics.ins-det",
    doi = "10.1093/ptep/ptaa125",
    journal = "PTEP",
    volume = "2021",
    number = "5",
    pages = "05A101",
    year = "2021"
}

@article{Talbot:2023pex,
    author = "Talbot, Colm and Golomb, Jacob",
    title = "{Growing pains: understanding the impact of likelihood uncertainty on hierarchical Bayesian inference for gravitational-wave astronomy}",
    eprint = "2304.06138",
    archivePrefix = "arXiv",
    primaryClass = "astro-ph.IM",
    doi = "10.1093/mnras/stad2968",
    journal = "Mon. Not. Roy. Astron. Soc.",
    volume = "526",
    number = "3",
    pages = "3495--3503",
    year = "2023"
}

@article{LIGOScientific:2020kqk,
    author = "Abbott, R. and others",
    collaboration = "LIGO Scientific, Virgo",
    title = "{Population Properties of Compact Objects from the Second LIGO-Virgo Gravitational-Wave Transient Catalog}",
    eprint = "2010.14533",
    archivePrefix = "arXiv",
    primaryClass = "astro-ph.HE",
    reportNumber = "LIGO-P2000077",
    doi = "10.3847/2041-8213/abe949",
    journal = "Astrophys. J. Lett.",
    volume = "913",
    number = "1",
    pages = "L7",
    year = "2021"
}

@article{Golomb:2022bon,
    author = "Golomb, Jacob and Talbot, Colm",
    title = "{Searching for structure in the binary black hole spin distribution}",
    eprint = "2210.12287",
    archivePrefix = "arXiv",
    primaryClass = "astro-ph.HE",
    doi = "10.1103/PhysRevD.108.103009",
    journal = "Phys. Rev. D",
    volume = "108",
    number = "10",
    pages = "103009",
    year = "2023"
}

@misc{Callister:2023tgi,
    author = "Callister, Thomas A. and Farr, Will M.",
    title = "{A Parameter-Free Tour of the Binary Black Hole Population}",
    eprint = "2302.07289",
    archivePrefix = "arXiv",
    primaryClass = "astro-ph.HE",
    month = "2",
    year = "2023"
}

@misc{Godfrey:2023oxb,
    author = "Godfrey, Jaxen and Edelman, Bruce and Farr, Ben",
    title = "{Cosmic Cousins: Identification of a Subpopulation of Binary Black Holes Consistent with Isolated Binary Evolution}",
    eprint = "2304.01288",
    archivePrefix = "arXiv",
    primaryClass = "astro-ph.HE",
    reportNumber = "LIGO-P2300073",
    month = "4",
    year = "2023"
}

@misc{Farah:2023swu,
    author = "Farah, Amanda M. and Fishbach, Maya and Holz, Daniel E.",
    title = "{Two of a Kind: Comparing big and small black holes in binaries with gravitational waves}",
    eprint = "2308.05102",
    archivePrefix = "arXiv",
    primaryClass = "astro-ph.HE",
    month = "8",
    year = "2023"
}

@misc{ligo_scientific_collaboration_and_virgo_2022_6513631,
  author       = {{LIGO Scientific Collaboration and  Virgo Collaboration}},
  title        = {GWTC-2.1: Deep Extended Catalog of Compact Binary
                   Coalescences Observed by LIGO and Virgo During the
                   First Half of the Third Observing Run - Parameter
                   Estimation Data Release
                  },
  month        = may,
  year         = 2022,
  publisher    = {Zenodo},
  version      = {v2},
  doi          = {10.5281/zenodo.6513631},
  url          = {https://doi.org/10.5281/zenodo.6513631},
}

@misc{ligo_scientific_collaboration_and_virgo_2023_8177023,
  author       = {{LIGO Scientific Collaboration and Virgo Collaboration and KAGRA Collaboration}},
  title        = {{GWTC-3: Compact Binary Coalescences Observed by 
                   LIGO and Virgo During the Second Part of the Third
                   Observing Run — Parameter estimation data release}},
  month        = oct,
  year         = 2023,
  publisher    = {Zenodo},
  doi          = {10.5281/zenodo.8177023},
  url          = {https://doi.org/10.5281/zenodo.8177023}
}

@article{Giacobbo:2018etu,
    author = "Giacobbo, Nicola and Mapelli, Michela",
    title = "{The progenitors of compact-object binaries: impact of metallicity, common envelope and natal kicks}",
    eprint = "1806.00001",
    archivePrefix = "arXiv",
    primaryClass = "astro-ph.HE",
    doi = "10.1093/mnras/sty1999",
    journal = "Mon. Not. Roy. Astron. Soc.",
    volume = "480",
    number = "2",
    pages = "2011--2030",
    year = "2018"
}

@article{Rodriguez:2019huv,
    author = "Rodriguez, Carl L. and Zevin, Michael and Amaro-Seoane, Pau and Chatterjee, Sourav and Kremer, Kyle and Rasio, Frederic A. and Ye, Claire S.",
    title = "{Black holes: The next generation\textemdash{}repeated mergers in dense star clusters and their gravitational-wave properties}",
    eprint = "1906.10260",
    archivePrefix = "arXiv",
    primaryClass = "astro-ph.HE",
    doi = "10.1103/PhysRevD.100.043027",
    journal = "Phys. Rev. D",
    volume = "100",
    number = "4",
    pages = "043027",
    year = "2019"
}

@article{Antonini:2016gqe,
    author = "Antonini, Fabio and Rasio, Frederic A.",
    title = "{Merging black hole binaries in galactic nuclei: implications for advanced-LIGO detections}",
    eprint = "1606.04889",
    archivePrefix = "arXiv",
    primaryClass = "astro-ph.HE",
    doi = "10.3847/0004-637X/831/2/187",
    journal = "Astrophys. J.",
    volume = "831",
    number = "2",
    pages = "187",
    year = "2016"
}

@article{Heinzel:2024jlc,
    author = "Heinzel, Jack and Mould, Matthew and \'Alvarez-L\'opez, Sof\'\i{}a and Vitale, Salvatore",
    title = "{High resolution nonparametric inference of gravitational-wave populations in multiple dimensions}",
    eprint = "2406.16813",
    archivePrefix = "arXiv",
    primaryClass = "astro-ph.HE",
    doi = "10.1103/PhysRevD.111.063043",
    journal = "Phys. Rev. D",
    volume = "111",
    number = "6",
    pages = "063043",
    year = "2025"
}

@article{Ivanova:2012vx,
    author = "Ivanova, N. and others",
    title = "{Common Envelope Evolution: Where we stand and how we can move forward}",
    eprint = "1209.4302",
    archivePrefix = "arXiv",
    primaryClass = "astro-ph.HE",
    doi = "10.1007/s00159-013-0059-2",
    journal = "Astron. Astrophys. Rev.",
    volume = "21",
    pages = "59",
    year = "2013"
}

@article{Tiwari:2017ndi,
    author = "Tiwari, Vaibhav",
    title = "{Estimation of the Sensitive Volume for Gravitational-wave Source Populations Using Weighted Monte Carlo Integration}",
    eprint = "1712.00482",
    archivePrefix = "arXiv",
    primaryClass = "astro-ph.HE",
    doi = "10.1088/1361-6382/aac89d",
    journal = "Class. Quant. Grav.",
    volume = "35",
    number = "14",
    pages = "145009",
    year = "2018"
}

@article{Heinzel:2023hlb,
    author = "Heinzel, Jack and Biscoveanu, Sylvia and Vitale, Salvatore",
    title = "{Probing correlations in the binary black hole population with flexible models}",
    eprint = "2312.00993",
    archivePrefix = "arXiv",
    primaryClass = "astro-ph.HE",
    doi = "10.1103/PhysRevD.109.103006",
    journal = "Phys. Rev. D",
    volume = "109",
    number = "10",
    pages = "103006",
    year = "2024"
}

@incollection{Vitale:2020aaz,
  title={Inferring the properties of a population of compact binaries in presence of selection effects},
  author={Vitale, Salvatore and Gerosa, Davide and Farr, Will M and Taylor, Stephen R},
  booktitle={Handbook of Gravitational Wave Astronomy},
  pages={1--60},
  year={2022},
  publisher={Springer}
}

@article{Mapelli:2020vfa,
    author = "Mapelli, Michela",
    title = "{Binary Black Hole Mergers: Formation and Populations}",
    eprint = "2105.12455",
    archivePrefix = "arXiv",
    primaryClass = "astro-ph.HE",
    doi = "10.3389/fspas.2020.00038",
    journal = "Front. Astron. Space Sci.",
    volume = "7",
    pages = "38",
    year = "2020"
}

@article{Mandel:2021smh,
    author = "Mandel, Ilya and Broekgaarden, Floor S.",
    title = "{Rates of compact object coalescences}",
    eprint = "2107.14239",
    archivePrefix = "arXiv",
    primaryClass = "astro-ph.HE",
    doi = "10.1007/s41114-021-00034-3",
    journal = "Living Rev. Rel.",
    volume = "25",
    number = "1",
    pages = "1",
    year = "2022"
}

@article{Antonini:2024het,
    author = "Antonini, Fabio and Romero-Shaw, Isobel M. and Callister, Thomas",
    title = "{Star Cluster Population of High Mass Black Hole Mergers in Gravitational Wave Data}",
    eprint = "2406.19044",
    archivePrefix = "arXiv",
    primaryClass = "astro-ph.HE",
    doi = "10.1103/PhysRevLett.134.011401",
    journal = "Phys. Rev. Lett.",
    volume = "134",
    number = "1",
    pages = "011401",
    year = "2025"
}

@article{Rinaldi:2025evs,
    author = "Rinaldi, Stefano and Toubiana, Alexandre and Gair, Jonathan R.",
    title = "{Trust the process: mapping data-driven reconstructions to informed models using stochastic processes}",
    eprint = "2506.05153",
    archivePrefix = "arXiv",
    primaryClass = "gr-qc",
    month = "6",
    year = "2025",
    journal={arXiv e-prints}
}

@article{Li:2023yyt,
    author = "Li, Yin-Jie and Wang, Yuan-Zhu and Tang, Shao-Peng and Fan, Yi-Zhong",
    title = "{Resolving the Stellar-Collapse and Hierarchical-Merger Origins of the Coalescing Black Holes}",
    eprint = "2303.02973",
    archivePrefix = "arXiv",
    primaryClass = "astro-ph.HE",
    doi = "10.1103/PhysRevLett.133.051401",
    journal = "Phys. Rev. Lett.",
    volume = "133",
    number = "5",
    pages = "051401",
    year = "2024"
}

@article{Alvarez-Lopez:2025ltt,
    author = "Alvarez-Lopez, Sofia and Heinzel, Jack and Mould, Matthew and Vitale, Salvatore",
    title = "{Nowhere Left to Hide: Revealing Realistic Gravitational-wave Populations in High Dimensions and High Resolution with PixelPop}",
    eprint = "2506.20731",
    archivePrefix = "arXiv",
    primaryClass = "astro-ph.HE",
    doi = "10.3847/2041-8213/ae81a9",
    journal = "Astrophys. J. Lett.",
    volume = "1006",
    number = "1",
    pages = "L5",
    year = "2026"
}

@unpublished{Alvarez-Lopez:inprep,
  author = "Alvarez-Lopez, Sofia and Heinzel, Jack and Vitale, Salvatore",
  year = "in prep",
  journal = {in preparation},
  title = "In preparation",
  note = "In preparation."
}

@article{LIGOScientific:2025pvj,
    author = "Abac, A. G. and others",
    collaboration = "LIGO Scientific, VIRGO, Virgo,, KAGRA",
    title = "{GWTC-4.0: Population Properties of Merging Compact Binaries}",
    eprint = "2508.18083",
    archivePrefix = "arXiv",
    primaryClass = "astro-ph.HE",
    reportNumber = "LIGO-P2400004",
    doi = "10.3847/2041-8213/ae771e",
    journal = "Astrophys. J. Lett.",
    volume = "1005",
    number = "2",
    pages = "L51",
    year = "2026"
}

@article{Tong:2025xir,
    author = "Tong, Hui and Callister, Thomas A. and Fishbach, Maya and Thrane, Eric and Antonini, Fabio and Stevenson, Simon and Romero-Shaw, Isobel M. and Dosopoulou, Fani",
    title = "{Subpopulation of low-mass, spinning black holes: Signatures of dynamical assembly}",
    eprint = "2511.05316",
    archivePrefix = "arXiv",
    primaryClass = "astro-ph.HE",
    doi = "10.1103/lnzm-d2k1",
    journal = "Phys. Rev. D",
    volume = "114",
    number = "8",
    pages = "083007",
    year = "2026"
}

@article{Heinzel:2025ogf,
    author = "Heinzel, Jack and Vitale, Salvatore",
    title = "{When (not) to trust Monte Carlo approximations for hierarchical Bayesian inference}",
    eprint = "2509.07221",
    archivePrefix = "arXiv",
    primaryClass = "astro-ph.HE",
    month = "9",
    year = "2025",
    journal={arXiv e-prints}
}

@article{Plunkett:2026pxt,
    author = "Plunkett, Cailin and Vitale, Salvatore and Callister, Thomas and Zevin, Michael",
    collaboration = "(Society of Physicists Interested in Non-Aligned Spins (SPINS)){\textdagger}, Society of Physicists Interested in Non-Aligned Spins (SPINS)",
    title = "{Signatures of a Subpopulation of Hierarchical Mergers in the GWTC-4 Gravitational-Wave Dataset}",
    eprint = "2601.07908",
    archivePrefix = "arXiv",
    primaryClass = "gr-qc",
    doi = "10.1103/n6p4-ftgq",
    journal = "Phys. Rev. Lett.",
    volume = "137",
    number = "2",
    pages = "021404",
    year = "2026"
}

@article{Wiktorowicz:2019dil,
    author = "Wiktorowicz, Grzegorz and Wyrzykowski, {\L}ukasz and Chruslinska, Martyna and Klencki, Jakub and Rybicki, Krzysztof A. and Belczynski, Krzysztof",
    title = "{Populations of stellar mass Black holes from binary systems}",
    eprint = "1907.11431",
    archivePrefix = "arXiv",
    primaryClass = "astro-ph.HE",
    doi = "10.3847/1538-4357/ab45e6",
    journal = "Astrophys. J.",
    month = "7",
    year = "2019"
}

@article{vanSon:2022ylf,
    author = "van Son, L. A. C. and de Mink, S. E. and Chruslinska, M. and Conroy, C. and Pakmor, R. and Hernquist, L.",
    title = "{The Locations of Features in the Mass Distribution of Merging Binary Black Holes Are Robust against Uncertainties in the Metallicity-dependent Cosmic Star Formation History}",
    eprint = "2209.03385",
    archivePrefix = "arXiv",
    primaryClass = "astro-ph.GA",
    doi = "10.3847/1538-4357/acbf51",
    journal = "Astrophys. J.",
    volume = "948",
    number = "2",
    pages = "105",
    year = "2023"
}

@article{vanSon:2022myr,
    author = "van Son, L. A. C. and de Mink, S. E. and Renzo, M. and Justham, S. and Zapartas, E. and Breivik, K. and Callister, T. and Farr, W. M. and Conroy, C.",
    title = "{No Peaks without Valleys: The Stable Mass Transfer Channel for Gravitational-wave Sources in Light of the Neutron Star{\textendash}Black Hole Mass Gap}",
    eprint = "2209.13609",
    archivePrefix = "arXiv",
    primaryClass = "astro-ph.HE",
    doi = "10.3847/1538-4357/ac9b0a",
    journal = "Astrophys. J.",
    volume = "940",
    number = "2",
    pages = "184",
    year = "2022"
}

@article{Vijaykumar:2026zjy,
    author = "Vijaykumar, Aditya and Farah, Amanda M. and Fishbach, Maya",
    title = "{The Maximum Mass Ratio of Hierarchical Binary Black Hole Mergers May Cause the q{\textendash}{\ensuremath{\chi}}$_{eff}$ Correlation}",
    eprint = "2601.03457",
    archivePrefix = "arXiv",
    primaryClass = "astro-ph.HE",
    doi = "10.3847/2041-8213/ae4878",
    journal = "Astrophys. J. Lett.",
    volume = "999",
    number = "2",
    pages = "L30",
    year = "2026"
}

@article{Antonini:2025ilj,
    author = "Antonini, Fabio and Romero-Shaw, Isobel M. and Callister, Thomas and Dosopoulou, Fani and Chattopadhyay, Debatri and Ginat, Yonadav Barry and Gieles, Mark and Mapelli, Michela",
    title = "{Gravitational-wave constraints on the pair-instability mass gap and nuclear burning in massive stars}",
    eprint = "2509.04637",
    archivePrefix = "arXiv",
    primaryClass = "astro-ph.HE",
    doi = "10.1038/s41550-026-02847-0",
    journal = "Nature Astron.",
    volume = "10",
    number = "7",
    pages = "1049--1056",
    year = "2026"
}

@article{Li:2025iux,
    author = "Li, Yin-Jie and Wang, Yuan-Zhu and Tang, Shao-Peng and Fan, Yi-Zhong",
    title = "{Aligned Hierarchical Black Hole Mergers in Active-Galactic-Nuclei Disks Revealed by GWTC-4}",
    eprint = "2509.23897",
    archivePrefix = "arXiv",
    primaryClass = "astro-ph.HE",
    doi = "10.1103/qyfv-wkv1",
    journal = "Phys. Rev. Lett.",
    volume = "137",
    number = "2",
    pages = "021407",
    year = "2026"
}

@article{Bartos:2026xlt,
    author = "Bartos, I. and Haiman, Z.",
    title = "{High-Spin BBH Subpopulation from AGN Accretion}",
    eprint = "2605.09351",
    archivePrefix = "arXiv",
    primaryClass = "astro-ph.HE",
    journal = {arXiv e-prints},
    month = "5",
    year = "2026"
}

@article{Li:2025rhu,
    author = "Li, Yin-Jie and Wang, Yuan-Zhu and Tang, Shao-Peng and Chen, Tong and Fan, Yi-Zhong",
    title = "{Revealing the $χ_{\rm eff}$-$q$ correlation among Coalescing Binary Black Holes and { Tentative} Evidence for AGN-driven Hierarchical Mergers}",
    eprint = "2501.09495",
    archivePrefix = "arXiv",
    primaryClass = "astro-ph.HE",
    doi = "10.3847/1538-4357/add535",
    journal = "Astrophys. J.",
    volume = "987",
    pages = "65",
    month = "1",
    year = "2025"
}

@article{Mandel:2018hfr,
    author = "Mandel, Ilya and Farmer, Alison",
    title = "{Merging stellar-mass binary black holes}",
    eprint = "1806.05820",
    archivePrefix = "arXiv",
    primaryClass = "astro-ph.HE",
    doi = "10.1016/j.physrep.2022.01.003",
    journal = "Phys. Rept.",
    volume = "955",
    pages = "1--24",
    year = "2022"
}

@article{Olejak:2024qxr,
    author = "Olejak, Aleksandra and Klencki, Jakub and Xu, Xiao-Tian and Wang, Chen and Belczynski, Krzysztof and Lasota, Jean-Pierre",
    title = "{Unequal-mass, highly-spinning binary black hole mergers in the stable mass transfer formation channel}",
    eprint = "2404.12426",
    archivePrefix = "arXiv",
    primaryClass = "astro-ph.HE",
    doi = "10.1051/0004-6361/202450480",
    journal = "Astron. Astrophys.",
    volume = "689",
    pages = "A305",
    year = "2024"
}

@article{McKernan:2024kpr,
    author = "McKernan, Barry and Ford, K. E. Saavik and Cook, Harrison E. and Delfavero, Vera and McPike, Emily and Nathaniel, Kaila and Postiglione, Jake and Ray, Shawn and O'Shaughnessy, Richard",
    title = "{McFACTS I: Testing the LVK AGN Channel with Monte Carlo for AGN Channel Testing and Simulation (McFACTS)}",
    eprint = "2410.16515",
    archivePrefix = "arXiv",
    primaryClass = "astro-ph.HE",
    doi = "10.3847/1538-4357/adf114",
    journal = "Astrophys. J.",
    volume = "990",
    number = "2",
    pages = "217",
    year = "2025"
}

@article{Cook:2024ajp,
    author = "Cook, Harrison E. and McKernan, Barry and Ford, K. E. Saavik and Delfavero, Vera and Nathaniel, Kaila and Postiglione, Jake and Ray, Shawn and McPike, Emily J. and O'Shaughnessy, Richard",
    title = "{McFACTS. II. Mass Ratio{\textendash}Effective Spin Relationship of Black Hole Mergers in the Active Galactic Nucleus Channel}",
    eprint = "2411.10590",
    archivePrefix = "arXiv",
    primaryClass = "astro-ph.HE",
    doi = "10.3847/1538-4357/adfd56",
    journal = "Astrophys. J.",
    volume = "993",
    number = "2",
    pages = "163",
    year = "2025"
}

@article{Stevenson:2019rcw,
    author = "Stevenson, Simon and Sampson, Matthew and Powell, Jade and Vigna-G{\'o}mez, Alejandro and Neijssel, Coenraad J. and Sz{\'e}csi, Dorottya and Mandel, Ilya",
    title = "{The impact of pair-instability mass loss on the binary black hole mass distribution}",
    journal = "Astrophys. J.",
    eprint = "1904.02821",
    archivePrefix = "arXiv",
    primaryClass = "astro-ph.HE",
    doi = "10.3847/1538-4357/ab3981",
    month = "4",
    year = "2019"
}

@article{Woosley:2021xba,
    author = "Woosley, S. E. and Heger, Alexander",
    title = "{The Pair-Instability Mass Gap for Black Holes}",
    eprint = "2103.07933",
    archivePrefix = "arXiv",
    primaryClass = "astro-ph.SR",
    doi = "10.3847/2041-8213/abf2c4",
    journal = "Astrophys. J. Lett.",
    volume = "912",
    number = "2",
    pages = "L31",
    year = "2021"
}

@article{Delfavero:2024fcc,
    author = "Delfavero, Vera and Ford, K. E. Saavik and McKernan, Barry and Cook, Harrison E. and Nathaniel, Kaila and Postiglione, Jake and Ray, Shawn and McPike, Emily and O'Shaughnessy, Richard",
    title = "{McFACTS III: Compact Binary Mergers from Active Galactic Nucleus Disks over an Entire Synthetic Universe}",
    eprint = "2410.18815",
    archivePrefix = "arXiv",
    primaryClass = "astro-ph.HE",
    doi = "10.3847/1538-4357/ade4c1",
    journal = "Astrophys. J.",
    volume = "989",
    number = "1",
    pages = "67",
    year = "2025"
}

@article{Cheng:2026bpc,
    author = "Cheng, April Qiu and Toubiana, Alexandre and Biscoveanu, Sylvia and Gair, Jonathan",
    title = "{Reversible-jump MCMC reveals binary black hole subpopulations with distinct redshift evolution}",
    eprint = "2605.25980",
    journal = {arXiv e-prints},
    archivePrefix = "arXiv",
    primaryClass = "astro-ph.HE",
    month = "5",
    year = "2026"
}

@article{Kimball:2020qyd,
    author = "Kimball, Chase and Talbot, Colm and Berry, Christopher P. L. and Zevin, Michael and Thrane, Eric and Kalogera, Vicky and Buscicchio, Riccardo and Carney, Matthew and Dent, Thomas and Middleton, Hannah and Payne, Ethan and Veitch, John and Williams, Daniel",
    title = "{Evidence for Hierarchical Black Hole Mergers in the Second LIGO--Virgo Gravitational Wave Catalog}",
    eprint = "2011.05332",
    archivePrefix = "arXiv",
    primaryClass = "astro-ph.HE",
    doi = "10.3847/2041-8213/ac0aef",
    journal = "Astrophys. J. Lett.",
    volume = "915",
    number = "2",
    pages = "L35",
    year = "2021"
}

@article{Godfrey:2026pbc,
    author = "Godfrey, Jaxen and van Son, Lieke and Farr, Ben",
    title = "{A Strongly Parametrized Mass Ratio Model for the Stable Mass Transfer Channel: a Case Study of the $10 \, \rm{M}_{\odot}$ Peak}",
    eprint = "2605.23083",
    journal = {arXiv e-prints},
    archivePrefix = "arXiv",
    primaryClass = "astro-ph.HE",
    month = "5",
    year = "2026"
}

@article{Tiwari:2023xff,
    author = "Tiwari, Vaibhav",
    title = "{What{\textquoteright}s in a binary black hole{\textquoteright}s mass parameter?}",
    eprint = "2304.03498",
    archivePrefix = "arXiv",
    primaryClass = "astro-ph.HE",
    doi = "10.1093/mnras/stad3155",
    journal = "Mon. Not. Roy. Astron. Soc.",
    volume = "527",
    number = "1",
    pages = "298--306",
    year = "2023"
}

@article{Essick:2025zed,
    author = "Essick, Reed and others",
    title = "{Compact binary coalescence sensitivity estimates with injection campaigns during the LIGO-Virgo-KAGRA Collaborations{\textquoteright} fourth observing run}",
    eprint = "2508.10638",
    archivePrefix = "arXiv",
    primaryClass = "gr-qc",
    doi = "10.1103/44x3-hv3y",
    journal = "Phys. Rev. D",
    volume = "112",
    number = "10",
    pages = "102001",
    year = "2025"
}

@article{Galaudage:2026opk,
    author = "Galaudage, Shanika",
    title = "{Compactness Peaks and Subpopulations: Probing Stellar Physics and Formation Channels of Merging Binary Black Holes}",
    eprint = "2605.25994",
    journal = {arXiv e-prints},
    archivePrefix = "arXiv",
    primaryClass = "astro-ph.HE",
    month = "5",
    year = "2026"
}

@article{Farah:2026jlc,
    author = "Farah, Amanda M. and Vijaykumar, Aditya and Fishbach, Maya",
    title = "{The Steep Redshift Evolution of the Hierarchical Binary Black Hole Merger Rate May Cause the z-{\ensuremath{\chi}}$_{eff}$ Correlation}",
    eprint = "2601.03456",
    archivePrefix = "arXiv",
    primaryClass = "astro-ph.HE",
    doi = "10.3847/2041-8213/ae4e19",
    journal = "Astrophys. J. Lett.",
    volume = "1001",
    number = "2",
    pages = "L40",
    year = "2026"
}

@article{Ray:2026uur,
    author = "Ray, Anarya and Mukherjee, Shirsha and Zevin, Michael and Kalogera, Vicky",
    title = "{On the Astrophysical Origin of Binary Black Hole Subpopulations: A Tale of Three Channels?}",
    eprint = "2603.17987",
    archivePrefix = "arXiv",
    primaryClass = "astro-ph.HE",
    reportNumber = "LIGO-P2600074",
    doi = "10.3847/2041-8213/ae80cb",
    journal = "Astrophys. J. Lett.",
    volume = "1005",
    number = "2",
    pages = "L55",
    year = "2026"
}

@article{Banagiri:2025dmy,
    author = "Banagiri, Sharan and Thrane, Eric and Lasky, Paul D.",
    title = "{Evidence for Three Subpopulations of Merging Binary Black Holes at Different Primary Masses}",
    eprint = "2509.15646",
    archivePrefix = "arXiv",
    primaryClass = "astro-ph.HE",
    doi = "10.1103/blyb-lqv6",
    journal = "Phys. Rev. Lett.",
    volume = "137",
    number = "2",
    pages = "021403",
    year = "2026"
}

@article{Wang:2025nhf,
    author = "Wang, Yuan-Zhu and Li, Yin-Jie and Gao, Shi-Jie and Tang, Shao-Peng and Fan, Yi-Zhong",
    title = "{A new group of low-spin 50M$_{⊙}${\textendash}70M$_{⊙}$ black holes and the high pair-instability mass cutoff}",
    eprint = "2510.22698",
    archivePrefix = "arXiv",
    primaryClass = "astro-ph.HE",
    doi = "10.1007/s11433-026-3004-6",
    journal = "Sci. China Phys. Mech. Astron.",
    volume = "69",
    number = "9",
    pages = "299562",
    year = "2026"
}

@misc{ligo_scientific_collaboration_and_virgo_2026_20275769,
  author       = {{LIGO Scientific Collaboration and Virgo Collaboration and KAGRA Collaboration}},
  title        = {GWTC-4.1: Parameter estimation data release},
  month        = may,
  year         = 2026,
  publisher    = {Zenodo},
  doi          = {10.5281/zenodo.20275769},
  url          = {https://doi.org/10.5281/zenodo.20275769},
}

@misc{ligo_scientific_collaboration_and_virgo_2026_20348005,
  author       = {{LIGO Scientific Collaboration and Virgo Collaboration and KAGRA Collaboration}},
  collaboration = {LIGO Scientific Collaboration and Virgo Collaboration and KAGRA Collaboration},
  title        = {GWTC-5.0: Parameter estimation data release (Part
                   1 of 2)
                  },
  month        = may,
  year         = 2026,
  publisher    = {Zenodo},
  doi          = {10.5281/zenodo.20348005},
  url          = {https://doi.org/10.5281/zenodo.20348005},
}

@misc{ligo_scientific_collaboration_and_virgo_2026_20348006,
  author       = {{LIGO Scientific Collaboration and Virgo Collaboration and KAGRA Collaboration}},
  title        = {GWTC-5.0: Parameter estimation data release (Part
                   2 of 2)
                  },
  month        = may,
  year         = 2026,
  publisher    = {Zenodo},
  doi          = {10.5281/zenodo.20348006},
  url          = {https://doi.org/10.5281/zenodo.20348006},
}

@misc{ligo_scientific_collaboration_2026_19500052,
  author       = {{LIGO Scientific Collaboration and
                  Virgo Collaboration and
                  KAGRA Collaboration}},
  title        = {GWTC-5.0: Cumulative Search Sensitivity Estimates},
  month        = apr,
  year         = 2026,
  publisher    = {Zenodo},
  doi          = {10.5281/zenodo.19500052},
  url          = {https://doi.org/10.5281/zenodo.19500052},
}

@article{LIGOScientific:2026sit,
    author = "Abac, A. G. and others",
    collaboration = "LIGO Scientific, VIRGO, KAGRA",
    title = "{GWTC-5.0: An Introduction to Version 5.0 of the Gravitational-Wave Transient Catalog}",
    eprint = "2605.27223",
    archivePrefix = "arXiv",
    primaryClass = "gr-qc",
    reportNumber = "LIGO-P2500701",
    journal = {arXiv e-prints},
    month = "5",
    year = "2026"
}

@article{LIGOScientific:2026ifv,
    author = "Abac, A. G. and others",
    collaboration = "LIGO Scientific, VIRGO, KAGRA",
    title = "{GWTC-5.0: Methods for Identifying and Characterizing Gravitational-wave Transients}",
    eprint = "2605.27224",
    archivePrefix = "arXiv",
    primaryClass = "gr-qc",
    reportNumber = "LIGO-P2600166",
    month = "5",
    journal = {arXiv e-prints},
    year = "2026"
}

@article{LIGOScientific:2026wfs,
    author = "Abac, A. G. and others",
    collaboration = "LIGO Scientific, VIRGO, KAGRA",
    title = "{GWTC-5.0: Observations from the Second Part of the Fourth LIGO-Virgo-KAGRA Observing Run and Updates to the Gravitational-Wave Transient Catalog}",
    eprint = "2605.27225",
    archivePrefix = "arXiv",
    primaryClass = "gr-qc",
    reportNumber = "LIGO-P2600152",
    month = "5",
    journal = {arXiv e-prints},
    year = "2026"
}

@misc{ligo_scientific_collaboration_2026_20292639,
  author       = {{LIGO Scientific Collaboration and
                  The Virgo Collaboration and
                  The KAGRA collaboration}},
  title        = {GWTC-5.0: Population Properties of Merging Compact
                   Binaries
                  },
  month        = may,
  year         = 2026,
  publisher    = {Zenodo},
  doi          = {10.5281/zenodo.20292639},
  url          = {https://doi.org/10.5281/zenodo.20292639},
}

@article{LIGOScientific:2026ctl,
    author = "Abac, A. G. and others",
    collaboration = "LIGO Scientific, VIRGO, KAGRA",
    title = "{GWTC-5.0: Population Properties of Merging Compact Binaries}",
    eprint = "2605.27226",
    archivePrefix = "arXiv",
    primaryClass = "astro-ph.HE",
    reportNumber = "LIGO-P2600045",
    journal = {arXiv e-prints},
    month = "5",
    year = "2026"
}

@article{Padhyegurjar:2026scg,
    author = "Padhyegurjar, Shaunak and Mukherjee, Suvodip",
    title = "{BBH-Genesis: Disentangling Binary Black Hole Formation Channels with GWTC-4}",
    journal = {arXiv e-prints},
    eprint = "2606.00234",
    archivePrefix = "arXiv",
    primaryClass = "astro-ph.HE",
    month = "5",
    year = "2026"
}

@article{Wolfe:2026dcq,
    author = "Wolfe, Noah E. and Mould, Matthew and Veitch, John and Vitale, Salvatore",
    title = "{Neural Bayesian updates to populations with growing gravitational-wave catalogs}",
    eprint = "2602.20277",
    archivePrefix = "arXiv",
    journal = {arXiv e-prints},
    primaryClass = "astro-ph.IM",
    month = "2",
    year = "2026"
}

@article{Roy:2025ktr,
    author = "Roy, Soumendra Kishore and van Son, Lieke A. C. and Farr, Will M.",
    title = "{A mid-thirties crisis: dissecting the properties of gravitational wave sources near the 35 solar mass peak}",
    eprint = "2507.01086",
    archivePrefix = "arXiv",
    primaryClass = "astro-ph.HE",
    reportNumber = "LIGO document number LIGO-P2500403",
    doi = "10.1088/1361-6382/ae1921",
    journal = "Class. Quant. Grav.",
    volume = "42",
    number = "22",
    pages = "225008",
    year = "2025"
}

@article{Flanagan:2026ayy,
    author = "Flanagan, Elizabeth and Antonini, Fabio and Callister, Thomas and Chattopadhyay, Debatri and Dosopoulou, Fani and Romero-Shaw, Isobel and Stegmann, Jakob",
    title = "{Transitions in the Mass-ratio and Spin Properties of Binary Black Holes in GWTC-5}",
    eprint = "2606.14472",
    archivePrefix = "arXiv",
    primaryClass = "astro-ph.HE",
    doi = "10.3847/2041-8213/aeb120",
    journal = "Astrophys. J. Lett.",
    volume = "1011",
    number = "2",
    pages = "L53",
    year = "2026"
}

@article{Ray:2026qer,
    author = "Ray, Anarya and Kalogera, Vicky",
    title = "{A Four-dimensional Model-agnostic Probe into the Astrophysical Origins of Binary Black Hole Subpopulations}",
    eprint = "2607.28622",
    archivePrefix = "arXiv",
    primaryClass = "astro-ph.HE",
    journal = {arXiv e-prints},
    month = "7",
    year = "2026"
}

@article{Guttman:2026cnv,
    author = "Guttman, Nir and Lasky, Paul D. and Thrane, Eric",
    title = "{Revealing Four Subpopulations of Binary Black-Hole Mergers with the Fifth Gravitational-Wave Transient Catalog}",
    eprint = "2607.22011",
    archivePrefix = "arXiv",
    primaryClass = "astro-ph.HE",
    month = "7",
    year = "2026",
    journal = {arXiv e-prints},
}

@article{Alvarez-Lopez:2026ymo,
    author = "Alvarez-Lopez, Sofia and Heinzel, Jack and Vitale, Salvatore",
    title = "{Evidence for additional structure in the effective spin distribution hints at multiple formation pathways in GWTC-5.0}",
    eprint = "2606.12205",
    archivePrefix = "arXiv",
    primaryClass = "astro-ph.HE",
    month = "6",
    year = "2026",
    journal = "arxiv-eprints"
}

@article{MaganaHernandez:2024qkz,
    author = "Maga{\~n}a Hernandez, Ignacio and Palmese, Antonella",
    title = "{Evidence of a new feature in the binary black hole mass distribution at 70M{\ensuremath{\odot}} from gravitational-wave observations}",
    eprint = "2407.02460",
    archivePrefix = "arXiv",
    primaryClass = "astro-ph.HE",
    doi = "10.1103/PhysRevD.111.083031",
    journal = "Phys. Rev. D",
    volume = "111",
    number = "8",
    pages = "083031",
    year = "2025"
}

@article{Gennari:2025nho,
    author = "Gennari, Vasco and Mastrogiovanni, Simone and Tamanini, Nicola and Marsat, Sylvain and Pierra, Gr{\'e}goire",
    title = "{Searching for additional structure and redshift evolution in the observed binary black hole population with a parametric time-dependent mass distribution}",
    eprint = "2502.20445",
    archivePrefix = "arXiv",
    primaryClass = "gr-qc",
    doi = "10.1103/ftw9-7xd5",
    journal = "Phys. Rev. D",
    volume = "111",
    number = "12",
    pages = "123046",
    year = "2025"
}

@article{Pierra:2026ffj,
    author = "Pierra, Gr{\'e}goire and Papadopoulos, Alexander",
    title = "{Heavy black-holes also matter in standard siren cosmology}",
    eprint = "2601.03257",
    archivePrefix = "arXiv",
    primaryClass = "astro-ph.CO",
    doi = "10.1088/1475-7516/2026/10/067",
    journal = "JCAP",
    volume = "10",
    pages = "067",
    year = "2026"
}

@article{Sridhar:2025kvi,
    author = "Sridhar, Omkar and Ray, Anarya and Kalogera, Vicky",
    title = "{Characterizing Binary Black Hole Subpopulations in GWTC-4 with Binned Gaussian Processes: On the Origins of the 35 M$_{⊙}$ Peak}",
    eprint = "2511.22093",
    archivePrefix = "arXiv",
    primaryClass = "astro-ph.HE",
    reportNumber = "LIGO-P2500712",
    doi = "10.3847/2041-8213/ae8011",
    journal = "Astrophys. J. Lett.",
    volume = "1005",
    number = "2",
    pages = "L54",
    year = "2026"
}

@article{Callister:2026llp,
    author = "Callister, T. A. and Mayer, C. C. A. and Flanagan, E. and Antonini, F.",
    title = "{Global Structure of the Compact Binary Population: The Twin and Mixed Sequences}",
    eprint = "2612.18858",
    archivePrefix = "arXiv",
    primaryClass = "astro-ph.HE",
    month = "12",
    year = "2026",
    journal = "arxiv-eprints"
}

@article{Heinzel:2026bqm,
    author = "Heinzel, Jack and Mould, Matthew",
    title = "{Equal- and unequal-mass subpopulations of binary black holes with distinct spins}",
    eprint = "2612.18144",
    archivePrefix = "arXiv",
    primaryClass = "astro-ph.HE",
    month = "12",
    year = "2026",
    journal = "arxiv-eprints"
}

@article{Li:2026iae,
    author = "Li, Yin-Jie and Wang, Yuan-Zhu and Tang, Shao-Peng and Fan, Yi-Zhong",
    title = "{Smoking-gun evidence for hierarchical black-hole mergers}",
    eprint = "2607.01121",
    archivePrefix = "arXiv",
    primaryClass = "astro-ph.HE",
    month = "7",
    year = "2026",
    journal = "arxiv-eprints"
}

@article{Dent:2026bmy,
    author = "Dent, Thomas and Sadiq, Jam and Lorenzo-Medina, Ana and Bustillo, Juan Calderon and Lundgren, Andrew",
    title = "{A three-dimensional atlas of the binary black hole population after GWTC-5}",
    eprint = "2612.27030",
    archivePrefix = "arXiv",
    primaryClass = "astro-ph.HE",
    month = "12",
    year = "2026",
    journal = "arxiv-eprints"
}

@article{Miller:2026jvo,
    author = "Miller, Simona J. and Heinzel, Jack and Farah, Amanda M. and {\'A}lvarez-L{\'o}pez, Sof{\'\i}a",
    title = "{Put priors on what you want to measure: strongly- versus weakly-parametrized models in gravitational-wave population analyses}",
    eprint = "2612.18010",
    archivePrefix = "arXiv",
    primaryClass = "gr-qc",
    reportNumber = "LIGO-P2600610",
    journal = "arxiv-eprints",
    month = "12",
    year = "2026"
}

@article{Rinaldi:2026cjb,
    author = "Rinaldi, Stefano",
    title = "{Expect the unexpected: Augmented mixture models for black-hole-population studies}",
    doi = "10.1051/0004-6361/202557376",
    journal = "Astron. Astrophys.",
    volume = "706",
    pages = "A361",
    year = "2026"
}

@article{DeRenzis:2026hcp,
    author = "De Renzis, Viola and Agapito, Alessandro and Mancarella, Michele",
    title = "{A weakly modelled view of the joint compact-binary mass plane: population structure and spectral-siren cosmology}",
    eprint = "2610.10535",
    archivePrefix = "arXiv",
    primaryClass = "gr-qc",
    journal = "arxiv-eprints",
    month = "10",
    year = "2026"
}
\bibliographystyle{aasjournal}

\end{document}